\documentclass[aps,prx,reprint,floatfix,superscriptaddress,longbibliography]{revtex4-2}

\usepackage[T1]{fontenc}
\usepackage{amsmath,amssymb,amsfonts,bm,mathtools}
\usepackage{graphicx}
\usepackage{microtype}
\usepackage[colorlinks=true,linkcolor=blue,citecolor=blue,urlcolor=blue]{hyperref}

\begin{document}

\title{Generalized Spin Squeezing: Emergent Macroscopic Few-Level Dynamics and Cat-State Generation}

\author{Zekai Wen}
\email[]{wenzj24@mails.tsinghua.edu.cn}
\affiliation{State Key Laboratory of Low-Dimensional Quantum Physics, Department of Physics, Tsinghua University, Beijing 100084, China}

\author{Yong-Chun Liu}
\email[]{ycliu@tsinghua.edu.cn}
\affiliation{State Key Laboratory of Low-Dimensional Quantum Physics, Department of Physics, Tsinghua University, Beijing 100084, China}
\affiliation{Frontier Science Center for Quantum Information, Beijing 100084, China}

\date{\today}

\begin{abstract}
Preparing macroscopic Schr\"odinger cat states in atomic ensembles is a central goal in quantum science. Here we study quench dynamics under generalized spin squeezing, generated by collective interactions that simultaneously raise or lower $q$ spins with $q \ge 3$. Starting from a coherent spin state at the north pole, semiclassical trajectories escape an unstable $q$-pronged polar saddle toward the south pole, whereas the quantum evolution breaks away from mean-field dynamics and develops an emergent macroscopic two- or three-level envelope, dressed by higher-frequency ripples that subside rapidly with $q$. Even in the thermodynamic limit, macroscopic observables retain a modulo-$2q$ dependence on the atom number. We explain these features by mapping the occupied Dicke subspace onto an inhomogeneous chiral tight-binding chain that sits naturally at a massless Su-Schrieffer-Heeger critical point, reconciling polar boundary localization with size-independent tunneling. Depending on chain-length parity, the ensemble either undergoes Rabi oscillations between the poles to form macroscopic cat states approaching the Heisenberg limit, or remains partially trapped near the initial state by a chiral zero mode. Our analytical theory quantitatively captures the resulting few-level envelope in the thermodynamic limit without free parameters. Finally, we construct an echo pulse sequence in a coupled spin system to synthesize quartic spin squeezing, identify the perturbative-order dilemma that governs high-order synthesis timescales, and show that a single rotation pulse enables phase readout near the Heisenberg limit from collective magnetization measurements alone.
\end{abstract}

\maketitle

\section{Introduction}
\label{sec:intro}

Atomic Schr\"odinger cat states, which are quantum superpositions of macroscopically distinct spin states, provide a direct testbed for macroscopic quantum coherence~\cite{Schrodinger1935,Mermin1990,Wineland2013} and enable quantum metrology at the Heisenberg limit~\cite{Bollinger1996,Giovannetti2004,Leibfried2004,Pezze2009,Degen2017,Pezze2018}. Despite rapid experimental progress across trapped ions~\cite{Molmer1999,Sackett2000,Monz2011}, superconducting circuits~\cite{DiCarlo2010,Song2019}, and Rydberg atom arrays~\cite{Omran2019}, existing preparation strategies rely on indirect dynamical pathways. Digital quantum circuits assemble multipartite entanglement sequentially through addressed gates on individual qubits~\cite{DiCarlo2010}. Collective one-axis twisting (OAT)~\cite{Pezze2018,Kitagawa1993,Ma2011,Wineland1994,Strobel2014} relies on the exact phase revival of $O(\sqrt{N})$ Dicke levels in an $N$-spin ensemble. Adiabatic protocols avoid multilevel interference by slowly sweeping an external field across a symmetry-breaking transition, where the closing energy gap limits the ramp speed~\cite{Micheli2003,CanevaLMG2008,Martinez2015,Campbell2015}. Quantum optimal control shapes time-dependent pulses numerically~\cite{Khaneja2005,Caneva2008,Doria2011,Caneva2011crab,Koch2022,Zhang2019,Huang2022,Mao2024}, typically optimizing protocols at fixed atom number with limited generalizability across system sizes. Across these approaches, macroscopic coherence is built through microscopic gate sequences, multilevel revivals, or externally steered trajectories, rather than emerging directly from autonomous few-level dynamics between macroscopic spin states.

Spin squeezing beyond quadratic order offers a natural route toward such dynamics. Standard squeezing creates or annihilates excitations in pairs, as realized by $a^2 + a^{\dagger 2}$ for a bosonic mode with annihilation operator $a$ or by two-axis twisting (TAT) $J_+^2 + J_-^2$ for a collective spin~\cite{Kitagawa1993,Ma2011,Liu2011,Huang2021,Hu2023,Bornet2023}. Generalizing this process to $q$-body transitions with $q \ge 3$ defines generalized squeezing, a problem debated in quantum optics for four decades~\cite{Fisher1984,Hong1985,Braunstein1987,Hillery1990}. For a bosonic mode, the generator $a^q + a^{\dagger q}$ is not essentially self-adjoint on the finite-Fock domain whenever $q \ge 3$~\cite{Fisher1984,Nagel1997,Fischer2026,Teretenkov2026}. Classical trajectories diverge in finite time, and unless a higher-order Kerr term regularizes the tail, the limiting evolution can depend on the parity of a Fock cutoff~\cite{Ashhab2025,Gordillo2026,Ashhab2026} or on how a diagonal regularizer is removed~\cite{FischerSingular2026}, even as higher-order bosonic squeezing enters experiments in superconducting resonators~\cite{Eriksson2024} and trapped-ion oscillators~\cite{Bazavan2026} and offers non-Gaussian metrological gain~\cite{GordilloPRR2026}. Replacing the bosonic mode with $N$ spin-$1/2$ particles yields compact generalized spin squeezing, $H_q = \chi_q(J_+^q + J_-^q)$, where $\chi_q$ is the $q$-body coupling strength and $J_\pm = J_x \pm i J_y$ are collective ladder operators for total spin $J = N/2$. On the compact Bloch sphere, finite dimensionality guarantees a unique unitary evolution, yet recent realizations of three- and four-body collective spin interactions in trapped ions~\cite{Katz2023} and cavity-QED ensembles~\cite{Luo2025} still reveal strongly nonclassical dynamics. In particular, theoretical studies at $q = 3$ observed pronounced $N \bmod 6$ sensitivity~\cite{ZhangPRR2026}, echoing parity effects in dissipative squeezing~\cite{Groszkowski2022}. What microscopic mechanism governs generalized spin squeezing across general $q$ and why discrete $N$ sensitivity survives in macroscopic ensembles have remained unclear.

In this paper, we establish an analytical theory of generalized spin squeezing for general order $q \ge 3$ and show that quench dynamics from a polar coherent state organize around an emergent macroscopic two- or three-level manifold that governs the slow collective envelope. Semiclassical trajectories capture the initial $t \propto N^{-q/2}$ escape from the unstable polar saddle~\cite{Braunstein1987,MunozArias2023}, yet break down once the wave packet crosses the equator toward the south pole. Collective observables remain sensitive to $N \bmod 2q$ as $N \to \infty$ and, for $q \ge 4$, display coherent Rabi-like oscillations. We explain both features by mapping the occupied Dicke subspace onto an inhomogeneous chiral tight-binding chain~\cite{Cai2021} that sits naturally at a massless Su-Schrieffer-Heeger (SSH) critical point~\cite{SSH1979,Verresen2018}. For all $q \ge 3$, boundary modes localized near the two poles become normalizable~\cite{Morice2022} and decouple from the bulk spectrum~\cite{Wojcik2005,Bruderer2012}, reconciling boundary localization with macroscopic tunneling. Depending on chain-length parity, chiral symmetry either pairs the two boundary modes into a tunneling doublet that forms macroscopic cat states approaching the Heisenberg limit, or pins an exact zero mode~\cite{Inui1994} that partially traps population near the initial pole, both slow envelopes captured quantitatively in the thermodynamic limit without free parameters. Finally, we construct a 16-segment echo pulse sequence in a coupled spin system~\cite{Jacobs2009,Huang2023,Choi2020} to synthesize $H_4$ from two-body interactions, clarify the perturbative-order dilemma that constrains physical synthesis rates, and show that reversing $H_q$ with a single collective rotation enables phase readout near the Heisenberg limit from magnetization measurements alone~\cite{ZhangPRR2026,Davis2016,Macri2016,Nolan2017,Colombo2022}.

\section{Model and Semiclassical Dynamics}
\label{sec:semiclassical}

We consider an ensemble of $N$ spin-$1/2$ particles governed by the $q$-body collective spin Hamiltonian, with $\hbar = 1$,
\begin{equation}
  H_q = \chi_q \left( J_+^q + J_-^q \right), \qquad q = 2, 3, 4, \ldots
  \label{eq:Hq_general}
\end{equation}
Here $J_\alpha = \frac{1}{2}\sum_{i=1}^N \sigma_\alpha^{(i)}$ ($\alpha = x,y,z$) are collective spin operators, $J_\pm = J_x \pm i J_y$ are collective ladder operators, and $\chi_q$ is the $q$-body coupling strength, where we take $\chi_q > 0$ without loss of generality. At $q = 2$, Eq.~\eqref{eq:Hq_general} reduces to standard TAT, $H_2 = 2\chi_2(J_x^2 - J_y^2)$~\cite{Kitagawa1993}. Our initial state is the north-pole coherent spin state $|J, J\rangle$, the simultaneous eigenstate of $\bm{J}^2$ and $J_z$ with total spin $J = N/2$.

\begin{figure*}[t]
  \centering
  \includegraphics[width=\textwidth]{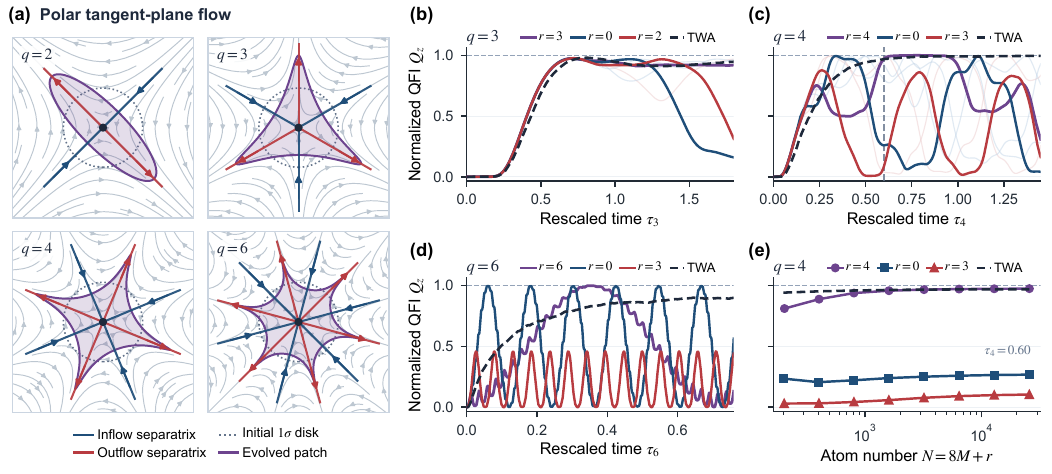}
  \caption{Phase-space geometry and quantum dynamics under $H_q$. (a)~Classical flow in the north-pole tangent plane for $q = 2, 3, 4$, and $6$. Blue and red curves mark incoming and outgoing zero-energy separatrices; dotted circles and purple patches show the initial $1\sigma$ coherent-state disk and its classical image at $\Delta\tau_q = 0.30, 0.30, 0.35$, and $0.58$. (b)--(d)~Normalized quantum Fisher information $Q_z(\tau_q)$ versus rescaled time $\tau_q = |\chi_q|N^{q/2}t$ for $q = 3, 4$, and $6$. Colored solid curves denote representative residue classes $r = N \bmod 2q$ for $N = 6402 + r$ ($q = 3$), $6400 + r$ ($q = 4$), and $6408 + r$ ($q = 6$), faint blue and red curves in (b) and (c) show the remaining classes, and black dashed curves give TWA simulations ($6 \times 10^3$ trajectories) at $N = 6402, 6400$, and $6408$. (e)~Size dependence of $Q_z$ at $\tau_4 = 0.60$ [vertical dashed line in (c)] for $N = 8M + r \in [200, 2.56 \times 10^4]$ alongside the TWA value ($5 \times 10^3$ trajectories, black dashed).}
  \label{fig:semiclassical}
\end{figure*}

To identify the characteristic timescale of the evolution, we first examine the classical limit $J \to \infty$ on the Bloch sphere. In canonical coordinates $(z, \phi)$ defined by $(J_x, J_y, J_z) = J(\sqrt{1-z^2}\cos\phi, \sqrt{1-z^2}\sin\phi, z)$ with $\{\phi, z\} = 1/J$, replacing spin operators by their classical expectation values gives
\begin{equation}
  \mathcal{H}_q(z, \phi) = 2\chi_q J^q (1 - z^2)^{q/2} \cos(q\phi).
  \label{eq:Hq_classical}
\end{equation}
The classical equations of motion are $\dot{z} = 2q\chi_q J^{q-1}(1-z^2)^{q/2}\sin(q\phi)$ and $\dot{\phi} = -2q\chi_q J^{q-1} z (1-z^2)^{q/2-1}\cos(q\phi)$. Besides $2q$ elliptic centers along the equator $z = 0$, $\mathcal{H}_q$ has two unstable fixed points at the poles $z = \pm 1$. At the north pole, $2q$ zero-energy meridians $\cos(q\phi) = 0$ intersect, alternating between $q$ outgoing separatrices with $\sin(q\phi) = -1$ and $q$ incoming separatrices with $\sin(q\phi) = +1$ [Fig.~\ref{fig:semiclassical}(a)].

The local stability of the pole changes qualitatively between $q = 2$ and $q \ge 3$. In terms of the polar radius $r_\perp = \sqrt{1 - z^2} \ll 1$, motion along an outgoing separatrix obeys $\dot{r}_\perp \simeq 2q\chi_q J^{q-1} r_\perp^{q-1}$. At $q = 2$, the pole is a hyperbolic saddle with $\dot{r}_\perp \propto r_\perp$. Quantum fluctuations of initial width $r_\perp(0) \sim N^{-1/2}$ then stretch exponentially and reach the equator in time $t \sim (\chi_2 N)^{-1} \ln N$~\cite{MunozArias2023}. For $q \ge 3$, the linear Jacobian vanishes at the pole, which forms a degenerate $q$-pronged saddle~\cite{Braunstein1987}. Integrating the nonlinear rate equation gives $r_\perp(t) = [r_\perp(0)^{-(q-2)} - 2q(q-2)\chi_q J^{q-1} t]^{-1/(q-2)}$, so trajectories linger near the polar bottleneck before diverging in finite time. When seeded at the coherent-state uncertainty $r_\perp(0) = N^{-1/2}$, where $z(0) = \sqrt{1 - 1/N}$, a classical trajectory reaches the equator $z = 0$ in time
\begin{equation}
  t_{\mathrm{fan}}^{(q)} = \frac{1}{2q|\chi_q| J^{q-1}} \int_0^{z(0)} \frac{dz}{(1 - z^2)^{q/2}} \simeq \frac{2^{q-2}}{q(q-2)|\chi_q| N^{q/2}}
  \label{eq:tfan}
\end{equation}
for $q \ge 3$. The integral is dominated by the polar region $z \to 1$ and gives $t_{\mathrm{fan}}^{(3)} \simeq \frac{2}{3}(|\chi_3|N^{3/2})^{-1}$~\cite{ZhangPRR2026} and $t_{\mathrm{fan}}^{(4)} \simeq \frac{1}{2}(|\chi_4|N^2)^{-1}$. On the compact sphere, the finite-time blowup of the tangent-plane approximation corresponds simply to crossing the equator and continuing toward the south pole. The same $N^{q/2}$ factor appears microscopically in the first Dicke matrix element $\langle J, J-q | J_-^q | J, J \rangle \simeq \sqrt{q!}\,N^{q/2}$, as well as in the north-pole Holstein-Primakoff expansion~\cite{Holstein1940} $J_- \simeq \sqrt{N}\,a^\dagger$, where $H_q \simeq \chi_q N^{q/2}(a^q + a^{\dagger q})$. We therefore introduce the dimensionless rescaled time $\tau_q = |\chi_q| N^{q/2} t$ and work with the rescaled Hamiltonian $\widetilde{H}_q = H_q / (|\chi_q| N^{q/2})$.

To track macroscopic polar coherence, we use the normalized quantum Fisher information for rotations about $J_z$. For pure states, this quantity equals the variance of the normalized magnetization $s_z = J_z / J \in [-1, 1]$:
\begin{equation}
  Q_z(\tau_q) = \frac{F_Q[|\psi(\tau_q)\rangle, J_z]}{N^2} = \langle s_z^2 \rangle - \langle s_z \rangle^2.
  \label{eq:Qz_def}
\end{equation}
Separable spin states satisfy $Q_z \le 1/N$, with $Q_z = 1/N$ at the standard quantum limit, whereas an equal superposition of $|J, J\rangle$ and $|J, -J\rangle$ reaches the Heisenberg limit $Q_z = 1$~\cite{Pezze2009}. For all $q \ge 3$, discrete rotational symmetry about the $z$ axis enforces $\langle J_x \rangle = \langle J_y \rangle = \langle J_+^2 \rangle = 0$ and makes the spin covariance matrix isotropic in the equatorial plane. Consequently, $J_z$ is the optimal collective sensing generator whenever $Q_z > \frac{1}{3} + \frac{2}{3N}$ (Appendix~\ref{app:isotropy}).

Figures~\ref{fig:semiclassical}(b)--\ref{fig:semiclassical}(d) compare exact quantum evolution at $N \approx 6.4 \times 10^3$ against semiclassical truncated Wigner approximation (TWA) simulations, which average classical trajectories over Gaussian initial fluctuations $J_{x,y}(0)/J \sim \mathcal{N}(0, 1/N)$~\cite{ZhangPRR2026}. Over the initial escape timescale $\tau_{\mathrm{fan}}^{(q)}$, TWA reproduces the rise of polar variance and captures the first peak near $\tau_3 \approx 0.70$ at $q = 3$. It then relaxes onto a smooth plateau independent of the integer value of $N$. Beyond this initial rise, the exact quantum dynamics depart sharply from TWA. At fixed $q$, quantum trajectories split into $2q$ distinct families labeled by the residue $r = N \bmod 2q$. Larger ensemble sizes do not wash out this discrete dependence [Fig.~\ref{fig:semiclassical}(e)], and the deviation from TWA does not decay with $N$.

The time dependence of the quantum curves is equally striking. Instead of settling onto a plateau, $Q_z(\tau_q)$ for $q \ge 4$ shows an early quantum shoulder near $\tau_4 \approx 0.25$ absent in TWA, followed by high-contrast oscillations that resemble two- or three-level Rabi flopping. Their waveform becomes increasingly sinusoidal as $q$ grows [Fig.~\ref{fig:semiclassical}(d)]. In some residue classes, $Q_z(\tau_q)$ periodically dips near zero while reaching peaks above $0.999$, such as $Q_z = 0.9997$ at $N = 6404$ for $q = 4$, indicating the formation of a macroscopic polar cat state. In other classes, such as $N = 6403$ ($r = 3$) at $q = 4$ or $N = 6411$ ($r = 3$) at $q = 6$, $Q_z(\tau_q)$ remains permanently bounded well below unity while oscillating at a markedly higher frequency [Figs.~\ref{fig:semiclassical}(c) and \ref{fig:semiclassical}(d)]. In standard collective spin models, $1/N$ serves as an effective Planck constant and semiclassical dynamics become exact as $N \to \infty$ at fixed classical precession time $t_{\mathrm{cl}} = |\chi_q|J^{q-1}t$. For $q \ge 3$, escaping the polar bottleneck requires the longer timescale $\tau_q = |\chi_q|N^{q/2}t \sim O(1)$, corresponding to a \emph{singular semiclassical limit} $t_{\mathrm{cl}} \propto N^{q/2 - 1} \to \infty$ in which the polar quantum generator $a^q + a^{\dagger q}$ remains $N$-independent and mean-field theory breaks down beyond initial saddle escape. Remarkably, even though the subsequent evolution spans both poles across macroscopically many spin flips, higher-order $Q_z(\tau_q)$ avoids multifrequency dephasing or irregular dynamics and exhibits clean few-level-like oscillations governed by $N \bmod 2q$. Understanding where this macroscopic few-level behavior comes from requires examining the exact quantum structure in Dicke space.

\section{Emergent Few-Level Dynamics}
\label{sec:effective}

\subsection{Chiral Dicke chain and modulo-\texorpdfstring{$2q$}{2q} structure}
\label{subsec:chain_mapping}

\begin{figure*}[t]
  \centering
  \includegraphics[width=\textwidth]{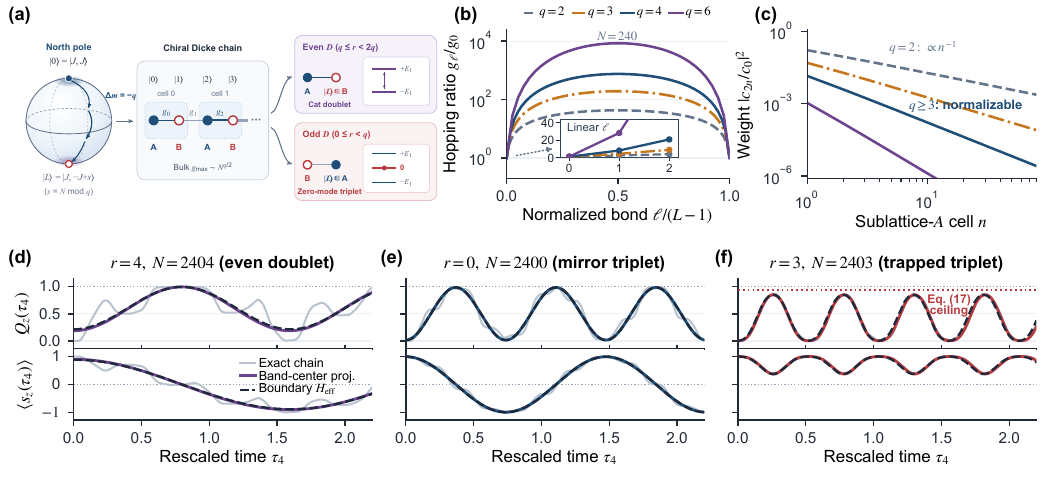}
  \caption{Chiral Dicke-chain mapping and boundary reduction. (a)~Mapping of $q$-spin polar transitions ($\Delta m = -q$) onto a bipartite chain with even ($A$, blue) and odd ($B$, red) sublattices. Depending on chain-length parity $D = L + 1$, the southern endpoint $|L\rangle = |J, -J + s\rangle$ terminates on $B$ to form a two-level cat doublet (even $D$) or on $A$ to form a three-level zero-mode triplet (odd $D$). (b)~End-normalized hopping profile $g_\ell / g_0$ versus $\ell / (L - 1)$ at $N = 240$ on a logarithmic scale. The inset plots the first three bonds $\ell = 0, 1, 2$ on a linear scale. (c)~Sublattice-$A$ zero-mode weight $|c_{2n}/c_0|^2$ versus unit-cell index $n$ [Eq.~\eqref{eq:zero_recurrence}] for $q = 2, 3, 4$, and $6$, using the colors and line styles of (b). (d)--(f)~Time evolution of $Q_z(\tau_4)$ (top) and $\langle s_z(\tau_4) \rangle$ (bottom) at $q = 4$ for $N = 2404$ ($r = 4$, purple), $N = 2400$ ($r = 0$, blue), and $N = 2403$ ($r = 3$, red). Light gray curves show exact full-chain dynamics, colored solid curves show two- or three-eigenstate band-center projections, and black dashed curves show the parameter-free boundary Hamiltonians of Eqs.~\eqref{eq:Heff_doublet} and \eqref{eq:Heff_triplet}. The red dotted line in (f) indicates the upper bound of Eq.~\eqref{eq:qz_ceiling}.}
  \label{fig:effective}
\end{figure*}

Permutation symmetry $[H_q, \bm{J}^2] = 0$ confines the evolution from $|J, J\rangle$ to the $(N+1)$-dimensional symmetric Dicke manifold $\{|J, m\rangle\}_{m=-J}^J$. Under collective rotations $R_\alpha(\theta) = e^{-i\theta J_\alpha}$, the ladder operators satisfy $R_z(\alpha) J_\pm^q R_z^\dagger(\alpha) = e^{\mp i q\alpha} J_\pm^q$, so $H_q$ obeys discrete $\mathbb{Z}_q$ rotational symmetry, $[H_q, R_z(2\pi/q)] = 0$. Repeated action of $J_-^q$ lowers $m$ in steps of $q$ and restricts $|J, J\rangle$ to the Krylov basis
\begin{equation}
  |\ell\rangle \equiv |J, J - q\ell\rangle, \qquad \ell = 0, 1, \ldots, L.
  \label{eq:chain_basis}
\end{equation}
Here $L = \lfloor N / q \rfloor$ is the maximum number of $q$-spin flips, $D = L + 1$ is the subspace dimension, and $s = N - qL = N \bmod q$ counts the unflipped spins left at the southern endpoint $|L\rangle = |J, -J + s\rangle$. In this basis, $\widetilde{H}_q$ takes the exact tridiagonal form
\begin{equation}
  \widetilde{H}_q = \sum_{\ell=0}^{L-1} g_\ell \left( |\ell+1\rangle\langle\ell| + |\ell\rangle\langle\ell+1| \right),
  \label{eq:Hq_chain}
\end{equation}
with positive dimensionless nearest-neighbor hoppings
\begin{equation}
  \begin{split}
    g_\ell &= \frac{1}{N^{q/2}} \sqrt{\frac{(N - q\ell)!}{(N - q\ell - q)!} \frac{(q\ell + q)!}{(q\ell)!}} \\
    &= \sqrt{\prod_{j=1}^q \frac{(N - q\ell - j + 1)(q\ell + j)}{N}}.
  \end{split}
  \label{eq:g_ell}
\end{equation}
Equation~\eqref{eq:Hq_chain} maps the many-body quench onto a single-particle quantum walk on a finite tight-binding chain with zero on-site potential [Fig.~\ref{fig:effective}(a)].

A rotation by half of the $\mathbb{Z}_q$ period, $\pi/q$, reverses the sign of $J_\pm^q$ and endows the chain with chiral symmetry. Within the Krylov subspace~\eqref{eq:chain_basis}, the unitary sublattice operator
\begin{equation}
  \Gamma = e^{i\pi J/q} R_z(\pi/q) = \sum_{\ell=0}^L (-1)^\ell |\ell\rangle\langle\ell|
  \label{eq:chiral_op}
\end{equation}
satisfies $\Gamma^2 = \mathbb{I}$ and $\{\Gamma, \widetilde{H}_q\} = 0$. In experiments, a single collective pulse $R_z(\pi/q)$ therefore flips $H_q \to -H_q$~\cite{ZhangPRR2026}, providing a built-in Loschmidt echo for metrological readout in Sec.~\ref{sec:synthesis}. In the energy spectrum, chiral symmetry pairs every nonzero eigenvalue $+E_m$ with $-E_m$. We partition the chain into the even sublattice $A$ of size $N_A = \lceil D/2 \rceil$, which contains the north pole $|0\rangle$, and the odd sublattice $B$ of size $N_B = \lfloor D/2 \rfloor$. Indexing the $2q$ residue classes by $r = q(L \bmod 2) + s$, the chiral sublattice index $\nu_\chi = N_A - N_B$~\cite{Inui1994} depends directly on chain-length parity,
\begin{equation}
  \nu_\chi = 1 - (L \bmod 2) = \begin{cases}
    1, & 0 \le r < q \quad (D \text{ odd}), \\
    0, & q \le r < 2q \quad (D \text{ even}).
  \end{cases}
  \label{eq:chiral_index}
\end{equation}
Because every bond $g_\ell$ is positive, the off-diagonal sublattice coupling block has full rank $N_B$, giving $\mathrm{rank}(\widetilde{H}_q) = 2 N_B = D - \nu_\chi$. Odd-site chains ($0 \le r < q$) necessarily host a unique exact zero mode $|\psi_0\rangle$ supported purely on sublattice $A$, whereas even-site chains ($q \le r < 2q$) have no zero mode. Two distinct ingredients thus shape the modulo-$2q$ classification: the remainder $s$ sets how the chain terminates near the south pole, while chain-length parity determines whether a zero mode exists at $E = 0$. This parity dichotomy provides a direct physical counterpart to truncated bosonic generalized squeezing~\cite{Ashhab2025,Ashhab2026} (see also depleted-pump models~\cite{AshhabReply2026}). Near the north pole, the Dicke chain matches the $q$-photon Fock ladder of $a^q + a^{\dagger q}$, while the angular-momentum floor $m \ge -J$ supplies a physical second boundary near the south pole whose sublattice termination and offset are fixed by $N$. In the $N \to \infty$ limit at fixed $\tau_q$, the two polar layers act as two semi-infinite $q$-photon bosonic ladders coupled across the zero-transit-time equatorial bulk, with $N \bmod 2q$ selecting their sublattice matching condition.

When $q$ divides $N$ ($s = 0$, corresponding to $r = 0$ and $r = q$), the southern endpoint coincides with the exact south pole $|J, -J\rangle$. The hoppings are then reflection symmetric, $g_{L-1-\ell} = g_\ell$, and $\widetilde{H}_q$ commutes within the Krylov subspace with the polar inversion operator $\mathcal{P} = \sum_{\ell=0}^L |L - \ell\rangle\langle\ell| = e^{i\pi J} R_x(\pi)$, so nondegenerate eigenstates carry definite mirror parity $c_{L-\ell} = \pm c_\ell$.

\subsection{Boundary localization and effective Hamiltonians}
\label{subsec:boundary_effective}

Chiral symmetry alone does not prevent dispersion. Even when $g_\ell$ arches across the chain, as in two-axis twisting at $q = 2$, a polar quench can still dissolve into a continuum of delocalized low-energy modes. What suppresses dispersion for $q \ge 3$ is the steeper superlinear arch of the Dicke hoppings at large $N$ [Fig.~\ref{fig:effective}(b)]. Within a few steps of the north pole, $\ell \ll L$, the extensive factor $N - q\ell \simeq N$ cancels out of Eq.~\eqref{eq:g_ell} and leaves an $N$-independent polar hopping $g_\ell \to \sqrt{(q\ell + q)!/(q\ell)!}$. Starting from $g_0 \to \sqrt{q!}$, these polar bonds stiffen abruptly already at the first interior step, with $g_1 / g_0 \to \sqrt{\binom{2q}{q}}$ rising from $4.5$ at $q = 3$ to $30.4$ at $q = 6$. Near the southern endpoint $m = L - 1 - \ell \ll L$, the hoppings soften back to order unity as $g_{L-1-m} \to \sqrt{(qm + q + s)!/(qm + s)!}$. Across the chain interior, by contrast, Stirling's formula gives $g_\ell \simeq N^{q/2}[x(1-x)]^{q/2}$ in terms of the macroscopic coordinate $x = q\ell/N$, peaking at the equator $x = 1/2$ with $g_{\max} \simeq (N/4)^{q/2}$.

This scale separation between order-unity polar bonds and $O(N^{q/2})$ equatorial hoppings decouples the initial state from the high-energy bulk. Because $\widetilde{H}_q$ couples $|0\rangle$ only to $|1\rangle$ with strength $g_0$, the initial state has zero mean energy and an $N$-independent energy width $g_0 \to \sqrt{q!}$. Nearly all of its spectral weight therefore remains confined near the band center~\cite{Ashhab2026}. Stepping inward from the north pole on sublattice $A$, a zero-energy amplitude obeys $g_{2j}c_{2j} + g_{2j+1}c_{2j+2} = 0$ and decays as
\begin{equation}
  \frac{c_{2n}}{c_0} = (-1)^n \prod_{j=0}^{n-1} \frac{g_{2j}}{g_{2j+1}}, \qquad |c_{2n}|^2 \propto n^{-q/2}.
  \label{eq:zero_recurrence}
\end{equation}
Across the intermediate region $1 \ll n \ll L$, the power-law tail in Eq.~\eqref{eq:zero_recurrence} follows from $g_\ell \propto (q\ell + \frac{q+1}{2})^{q/2}$, which yields $g_{2j}/g_{2j+1} \simeq 1 - q/(4j)$. At $q = 2$, the northern norm sum $\sum_n |c_{2n}/c_0|^2$ diverges logarithmically with $N$, so the polar amplitude vanishes as $N \to \infty$ and the initial state dissolves into bulk modes [Fig.~\ref{fig:effective}(c)]. For every $q \ge 3$, the series converges~\cite{Morice2022}. Band-center modes then remain normalizable in the thermodynamic limit, concentrating their probability within a few Dicke steps of the two poles while decaying as $N^{-q/2}$ across the equator.

To see how the two polar boundaries hybridize across the interior, consider first detaching the bare endpoints $P = \mathrm{span}\{|0\rangle, |L\rangle\}$ by setting $g_0 = g_{L-1} = 0$. Both endpoints then sit at zero energy, decoupled from the interior chain $\widetilde{H}_{\mathrm{int}}$ on sites $1$ through $L - 1$. Restoring the end coupling $V = g_0|0\rangle\langle 1| + g_{L-1}|L\rangle\langle L-1|$ for $N \ge 2q$ and eliminating the interior amplitudes yields the exact Feshbach-Schur equation~\cite{Wojcik2005,Bruderer2012}
\begin{equation}
  H_{\mathrm{eff}}(E)|\psi_P\rangle = V(E - \widetilde{H}_{\mathrm{int}})^{-1} V^\dagger |\psi_P\rangle = E|\psi_P\rangle,
  \label{eq:feshbach_schur}
\end{equation}
because $\widetilde{H}_q$ contains no direct hopping inside $P$. Whether the interior resolvent $(E - \widetilde{H}_{\mathrm{int}})^{-1}$ is regular or singular at $E = 0$ divides the dynamics according to chain-length parity.

On an even-site chain ($L = 2M + 1$), the $2M$-site interior Hamiltonian $\widetilde{H}_{\mathrm{int}}$ has no zero mode and is invertible at $E = 0$. Chiral symmetry makes $\widetilde{H}_{\mathrm{int}}^{-1}$ purely off-diagonal between sublattices, so its diagonal entries at $|1\rangle$ and $|2M\rangle$ vanish identically. Both diagonal self-energies in $H_{\mathrm{eff}}(0)$ therefore remain strictly zero even when a nonzero remainder $s$ breaks mirror symmetry between the poles. Virtual tunneling across the interior leaves only an off-diagonal coupling $\varepsilon_0 = -g_0 g_{2M}\langle 1|\widetilde{H}_{\mathrm{int}}^{-1}|2M\rangle$, pairing the two ends into a resonant doublet near $\pm |\varepsilon_0|$. On an odd-site chain ($L = 2M$), the $(2M-1)$-site interior hosts its own normalized zero mode $|z\rangle$ on sublattice $B$. Because $|z\rangle$ sits in exact resonance with the endpoints, the resolvent diverges as $|z\rangle\langle z|/E$ near $E = 0$ and $|z\rangle$ must be retained explicitly alongside $|0\rangle$ and $|L\rangle$~\cite{Bruderer2012}. In the resulting resonant three-level system, the two endpoints couple to $|z\rangle$ with bare amplitudes $v_L = g_0\langle 1|z\rangle$ and $v_R = g_{2M-1}\langle 2M-1|z\rangle$. One polar superposition decouples from $|z\rangle$ as a stationary dark state at $E = 0$, whereas the orthogonal bright combination oscillates with $|z\rangle$.

Because the end-bond ratio $g_0 / g_1$ stays finite as $N \to \infty$, quantitative predictions require dressing the bare endpoints with their convergent polar tails on the nonresonant interior modes (Appendix~\ref{app:effective}). On an even-site chain, iterating Eq.~\eqref{eq:zero_recurrence} inward from $c_0 = 1$ builds a dressed northern state $|u_L\rangle$ on sublattice $A$ with norm squared $Z_L = \langle u_L|u_L\rangle$. The symmetric inward recurrence from $|L\rangle$ builds $|u_R\rangle$ on sublattice $B$ with norm squared $Z_R$. Since $|u_L\rangle$ satisfies the zero-energy recurrence on every interior bond, only the final bond survives in $\widetilde{H}_q|u_L\rangle = \varepsilon_0|L\rangle$. Projecting $\widetilde{H}_q$ onto the normalized states $|\mathcal{L}\rangle = Z_L^{-1/2}|u_L\rangle$ and $|\mathcal{R}\rangle = Z_R^{-1/2}|u_R\rangle$ rescales the bare tunneling by $(Z_L Z_R)^{-1/2}$ and yields
\begin{equation}
  \begin{aligned}
    \widetilde{H}_{\mathrm{eff}}^{(2)} &= (-1)^M \widehat{E}_2 \left( |\mathcal{L}\rangle\langle\mathcal{R}| + |\mathcal{R}\rangle\langle\mathcal{L}| \right), \\
    \widehat{E}_2 &= \frac{|\varepsilon_0|}{\sqrt{Z_L Z_R}} = \frac{1}{\sqrt{Z_L Z_R}} \frac{\prod_{j=0}^M g_{2j}}{\prod_{j=0}^{M-1} g_{2j+1}}.
  \end{aligned}
  \label{eq:Heff_doublet}
\end{equation}
Because $\langle\mathcal{R}|0\rangle = 0$, projecting $|0\rangle$ onto $\{|\mathcal{L}\rangle, |\mathcal{R}\rangle\}$ initializes the doublet directly in $|\mathcal{L}\rangle$ and drives resonant Rabi flopping between the two dressed polar states with half-splitting $\widehat{E}_2$. Within this doublet, the mean magnetization $\langle s_z(\tau_q) \rangle$ oscillates sinusoidally between $m_L = \langle\mathcal{L}|s_z|\mathcal{L}\rangle$ and $m_R = \langle\mathcal{R}|s_z|\mathcal{R}\rangle$ at angular frequency $2\widehat{E}_2$, making $Q_z^{(2)}(\tau_q)$ a quadratic polynomial in $\cos(2\widehat{E}_2\tau_q)$. Because the hoppings soften again near the south end, $|\mathcal{L}\rangle$ carries a small reflected southern tail that reduces $m_L$ slightly below unity. This tail produces the initial slow-envelope offset $Q_z^{(2)}(0) \simeq 1 - m_L^2$ in Fig.~\ref{fig:effective}(d), which cancels against excited modes in the exact initial state.

On an odd-site chain, eliminating the nonzero-energy interior modes dresses the two endpoints into states $|u_L\rangle$ and $|u_R\rangle$ on sublattice $A$ satisfying $\widetilde{H}_q|u_{L,R}\rangle = v_{L,R}|z\rangle$ (Appendix~\ref{app:effective}). Because both states reside on sublattice $A$, they share a finite $2 \times 2$ overlap matrix $S_{\mu\nu} = \langle u_\mu|u_\nu\rangle$. Symmetric orthonormalization $(|\mathcal{L}\rangle, |\mathcal{R}\rangle) = (|u_L\rangle, |u_R\rangle) S^{-1/2}$ produces the effective three-level Hamiltonian
\begin{equation}
  \begin{aligned}
    \widetilde{H}_{\mathrm{eff}}^{(3)} &= \tilde{v}_L |\mathcal{L}\rangle\langle z| + \tilde{v}_R |\mathcal{R}\rangle\langle z| + \mathrm{H.c.}, \\
    \widehat{E}_3 &= \sqrt{\tilde{v}_L^2 + \tilde{v}_R^2} = \sqrt{\bm{v}^T S^{-1}\bm{v}},
  \end{aligned}
  \label{eq:Heff_triplet}
\end{equation}
with renormalized couplings $(\tilde{v}_L, \tilde{v}_R)^T = S^{-1/2}\bm{v}$ for $\bm{v} = (v_L, v_R)^T$. The dark superposition $|D\rangle = (\tilde{v}_R|\mathcal{L}\rangle - \tilde{v}_L|\mathcal{R}\rangle)/\widehat{E}_3$ decouples from $|z\rangle$ and coincides with the exact full-chain zero mode $|\psi_0\rangle$. Its orthogonal partner $|B\rangle = (\tilde{v}_L|\mathcal{L}\rangle + \tilde{v}_R|\mathcal{R}\rangle)/\widehat{E}_3$ couples to $|z\rangle$ with amplitude $\widehat{E}_3$; interference with $|D\rangle$ makes $Q_z^{(3)}(\tau_q)$ a quartic polynomial in $\cos(\widehat{E}_3\tau_q)$. Although chiral symmetry forbids diagonal detunings, a strong coupling asymmetry $|\tilde{v}_R| \gg |\tilde{v}_L|$ acts analogously to detuning in standard Rabi flopping. It locks most of the initial weight into the stationary dark state while raising $\widehat{E}_3$, accounting for both the suppressed ceiling and the rapid oscillations of the $r = 3$ curves in Figs.~\ref{fig:semiclassical}(c) and \ref{fig:semiclassical}(d).

Figures~\ref{fig:effective}(d)--\ref{fig:effective}(f) test this reduction against exact full-chain dynamics in two steps. First, diagonalizing $\widetilde{H}_q$ numerically and projecting the state and $s_z, s_z^2$ onto the lowest doublet $\pm E_1$ or central triplet $\{0, \pm E_1\}$ isolates the slow envelope. Across all $2q$ residue classes at $N \approx 2.4 \times 10^3$, these two or three eigenstates carry over $79\%$, $92\%$, and $99\%$ of the initial-state weight for $q = 3$, $4$, and $6$, respectively. The remaining excited modes add higher-frequency modulations, including the early saddle-escape shoulder near $\tau_4 \approx 0.25$ in Fig.~\ref{fig:effective}(d), whose amplitude subsides rapidly as $q$ increases. Second, $N$ and $q$ play distinct roles in this reduction: taking $N \to \infty$ at fixed $q \ge 3$ does not make the two- or three-level subspace strictly invariant, but freezes a dominant, $N$-independent spectral weight onto the band-center manifold to set the macroscopic slow envelope, whereas increasing $q$ suppresses residual excited-mode ripples through the $N$-independent bond ratio $g_0/g_1 \to \binom{2q}{q}^{-1/2}$ (Appendix~\ref{app:effective}). The dressed energies reproduce the exact $E_1$ to within $7.9\%$, $1.7\%$, $0.39\%$, and $0.12\%$ across all $2q$ residue classes for $q = 3$, $4$, $5$, and $6$, respectively. Evolving directly under Eqs.~\eqref{eq:Heff_doublet} and \eqref{eq:Heff_triplet} without matrix diagonalization reproduces the band-center envelopes across the doublet, mirror-triplet, and trapped-triplet regimes. Back on the Bloch sphere, $|\mathcal{L}\rangle$ and $|\mathcal{R}\rangle$ represent macroscopically distinct polar spin wave packets separated by $O(N)$ spin flips, establishing autonomous few-level dynamics under a static collective Hamiltonian.

\subsection{Thermodynamic limit and cat-state generation}
\label{subsec:thermodynamic_limit}

\begin{figure}[t]
  \centering
  \includegraphics[width=\columnwidth]{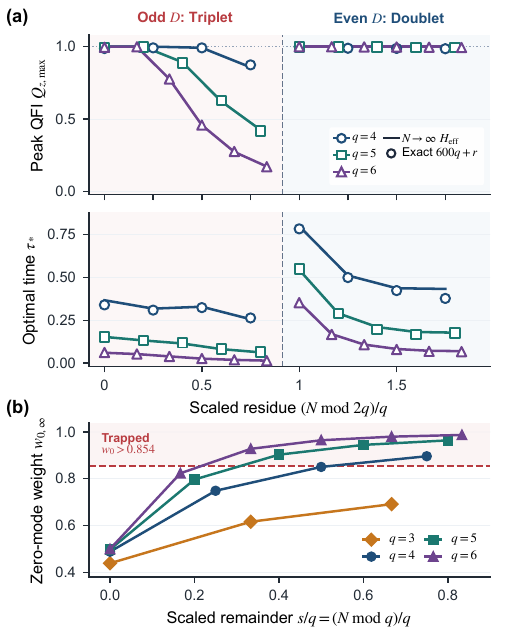}
  \caption{Thermodynamic-limit phase diagram across modulo-$2q$ residue classes. (a)~First slow-envelope peak normalized quantum Fisher information $Q_{z,\max}$ (top) and optimal rescaled time $\tau_*$ (bottom) as functions of $(N \bmod 2q)/q$ for $q = 4$, $5$, and $6$. Solid lines represent the parameter-free $N \to \infty$ boundary theory, open symbols show exact full-chain maxima at the first cat-state peak for $N = 600q + r$, and the vertical dashed line separates odd-$D$ triplets ($0 \le r/q < 1$) from even-$D$ doublets ($1 \le r/q < 2$). (b)~Asymptotic north-pole zero-mode weight $w_{0,\infty}(q, s)$ [Eq.~\eqref{eq:w0_limit}] versus $s/q = (N \bmod q)/q$ in the odd-$D$ classes for $q = 3, 4, 5$, and $6$. The horizontal dashed line and shaded region mark the trapping regime $w_0 > (1 + 1/\sqrt{2})/2 \approx 0.854$.}
  \label{fig:limit}
\end{figure}

Taking $N \to \infty$ at fixed residue $r$ reveals why single-atom sensitivity persists in macroscopic ensembles. Propagating across the arch-shaped chain, the zero-energy profile $|c_{2n}|^2$ decays as $n^{-q/2}$ into the interior and falls to $O(N^{-q/2})$ near the equator. It then rises back to order unity near the southern boundary where the hoppings soften again. For $q \ge 3$, every normalization and expectation sum in Eqs.~\eqref{eq:Heff_doublet} and \eqref{eq:Heff_triplet} concentrates within a few steps of the two poles. Each polar boundary layer is characterized solely by the number of minority spins $a$ at its outermost sublattice site. Specifically, $a = 0$ at $|0\rangle$ and $a = s$ at $|L\rangle$, whereas one bond inward $a = q$ at $|1\rangle$ and $a = q + s$ at $|L-1\rangle$.

Within a polar layer of offset $a$, Euler Gamma functions reduce the zero-energy recurrence to a universal spatial profile $k_a(n)$. Its asymptotic tail $k_a(n) \simeq (2qn)^{-q/2} \simeq 1/g_{2n}$ matches the local rescaled transit time across unit cell $n$ (Appendix~\ref{app:thermodynamic}), defining the \emph{polar dwell time}
\begin{equation}
  \begin{aligned}
    \mathcal{T}_a &= \sum_{n=0}^\infty k_a(n), \\
    k_a(n) &= (2q)^{-q/2} \prod_{j=1}^q \frac{\Gamma\bigl(n + \frac{a+j}{2q}\bigr)}{\Gamma\bigl(n + \frac{a+q+j}{2q}\bigr)}.
  \end{aligned}
  \label{eq:boundary_series}
\end{equation}
Matching the northern and southern $(2qn)^{-q/2}$ tails across the symmetric bulk arch places both poles on this common rescaled-time scale. Whereas $\mathcal{T}_a$ diverges at $q = 2$, the $n^{-q/2}$ decay ensures convergence for all $q \ge 3$, and stiffer near-boundary hoppings make $\mathcal{T}_a$ decrease strictly with the offset $a$. For the odd-site zero mode $|\psi_0\rangle$, the northern and southern layers contribute $\mathcal{T}_0$ and $\mathcal{T}_s$, while the bare north pole $|0\rangle$ contributes $k_0(0)$. The north-pole zero-mode weight $w_0(N) = |\langle \psi_0 | 0 \rangle|^2$ therefore converges to
\begin{equation}
  w_{0,\infty}(q, s) = \frac{k_0(0)}{\mathcal{T}_0 + \mathcal{T}_s} = \frac{k_0(0)}{\mathcal{T}_0}\,\frac{\mathcal{T}_0}{\mathcal{T}_0 + \mathcal{T}_s}.
  \label{eq:w0_limit}
\end{equation}
Here $k_0(0)/\mathcal{T}_0$ is the northern-layer fraction residing on $|0\rangle$, which approaches unity as $q$ grows, while $\mathcal{T}_0 / (\mathcal{T}_0 + \mathcal{T}_s)$ partitions $|\psi_0\rangle$ between the two poles in proportion to their dwell times. Because $|\psi_0\rangle$ satisfies the zero-energy recurrence without subspace truncation, Eq.~\eqref{eq:w0_limit} is exact as $N \to \infty$ for every $q \ge 3$. For the even-site doublet, the asymptotic splitting and polar magnetizations reduce to closed expressions in $\mathcal{T}_0$, $\mathcal{T}_s$, $\mathcal{T}_q$, and $\mathcal{T}_{q+s}$ (while odd-site triplets also enter through their partial dwell sums; Appendix~\ref{app:thermodynamic}); in particular, $\widehat{E}_{2,\infty}(q, s) = [(\mathcal{T}_0 + \mathcal{T}_{q+s})(\mathcal{T}_s + \mathcal{T}_q)]^{-1/2}$ is the inverse geometric mean of the two dressed polar dwell times. Because $N$ drops out while $s$ and chain-length parity remain explicit, all $2q$ residue classes stay distinct in the thermodynamic limit [Fig.~\ref{fig:limit}(a)]. At fixed bare coupling $\chi_q$, the physical cat-state time $t_* \simeq \tau_*(q, r)(|\chi_q|N^{q/2})^{-1}$ combines the $N^{-q/2}$ saddle-escape scaling with an $O(1)$ prefactor set by the residue $r$.

Two consequences govern cat-state generation as $N \to \infty$. First, in every even-site doublet class, the probability of $|\mathcal{L}\rangle$ and $|\mathcal{R}\rangle$ lies within $O(1)$ steps of $s_z = \pm 1$, driving $\langle s_z^2 \rangle \to 1$ and reducing the variance envelope to $Q_z^{(2)}(\tau_q) \to 1 - \langle s_z(\tau_q) \rangle^2$. Because $\mathcal{T}_a$ decreases strictly with $a$, the northern dwell time $\mathcal{T}_0$ of $|\mathcal{L}\rangle$ always exceeds its reflected southern contribution $\mathcal{T}_{q+s}$, ensuring a net northern polarization $m_L = (\mathcal{T}_0 - \mathcal{T}_{q+s})/(\mathcal{T}_0 + \mathcal{T}_{q+s}) > 0$. By the same monotonicity, $\mathcal{T}_s > \mathcal{T}_q$ gives a net southern polarization $m_R = -(\mathcal{T}_s - \mathcal{T}_q)/(\mathcal{T}_s + \mathcal{T}_q) < 0$. Rabi flopping between $|\mathcal{L}\rangle$ and $|\mathcal{R}\rangle$ therefore sweeps $\langle s_z(\tau_q) \rangle$ continuously across zero at
\begin{equation}
  \tau_*^{(2)}(q, s) = \frac{1}{\widehat{E}_{2,\infty}(q, s)} \arcsin\sqrt{\frac{m_L}{m_L - m_R}},
  \label{eq:tau_star_doublet}
\end{equation}
where the doublet envelope reaches $Q_{z,\max}^{(2)} = 1$ in every even-site class [Fig.~\ref{fig:limit}(a)] by balancing the weights of the northern and southern polar wave packets in the coherent superposition. These Heisenberg-limited states are macroscopic polar wave-packet superpositions rather than strict two-state Greenberger-Horne-Zeilinger (GHZ) states $(|J, J\rangle + e^{i\varphi}|J, -J\rangle)/\sqrt{2}$~\cite{Greenberger1990}. Whenever $s \ne 0$, $|J, -J\rangle$ lies outside the Krylov chain. Even at $s = 0$, chiral and mirror symmetries in the mirror triplet class $r = 0$ force $\langle J, \pm J|\psi(\tau_q)\rangle$ to stay real and cap the bare-pole GHZ fidelity at $1/2$, although the polar wave packets concentrate within $O(1)$ Dicke steps of $s_z = \pm 1$ and achieve $Q_z \to 1$. Only in the mirror doublet class $r = q$ does $|L\rangle$ coincide with $|J, -J\rangle$ without a zero mode. Near $\tau_*^{(2)} = \frac{\pi}{4}(\mathcal{T}_0 + \mathcal{T}_q)$, exact evolution balances the two bare poles with bare-pole GHZ fidelity exceeding $0.99$ at large $N$ for $q \ge 4$.

Second, in the odd-site triplet classes, the stationary zero mode retains a constant overlap $w_0 = |\langle \psi_0 | 0 \rangle|^2$ with the initial state. Even under maximal destructive interference from all nonzero-energy modes, the bare north-pole occupation satisfies $P_0(\tau_q) = |\langle 0 | \psi(\tau_q) \rangle|^2 \ge [\max(0, 2w_0 - 1)]^2 \equiv p_{\min}$ at all times. Whenever $w_0$ exceeds $(1 + 1/\sqrt{2})/2 \approx 0.854$, more than half of the probability remains permanently on $|0\rangle$ ($p_{\min} > 1/2$), imposing the all-time variance ceiling
\begin{equation}
  Q_z(\tau_q) \le \left(\frac{2qL}{N}\right)^2 p_{\min}(1 - p_{\min}) < 1.
  \label{eq:qz_ceiling}
\end{equation}
Larger remainders $s$ stiffen the southern bonds, shorten $\mathcal{T}_s$ relative to $\mathcal{T}_0$ in Eq.~\eqref{eq:w0_limit}, and push $w_{0,\infty}$ across this threshold for $q \ge 4$ [Fig.~\ref{fig:limit}(b)]. At $q = 4$, for instance, the odd-site classes $r = 0, 1, 2$ still reach or approach unity variance. By contrast, $r = 3$ enters the trapped regime ($w_{0,\infty} = 0.896$), retaining over $62\%$ of the population at the north pole and capping the triplet envelope peak at $0.858$ [Fig.~\ref{fig:effective}(f)]. At larger $q$, chiral trapping spans an increasing fraction of the odd-site classes while preserving $F_Q \propto N^2$ Heisenberg scaling, as compiled across all residue classes in Table~\ref{tab:asymptotic} (Appendix~\ref{app:thermodynamic}).

\section{Topological Criticality}
\label{sec:topology}

Section~\ref{sec:effective} showed that for $q \ge 3$, $H_q$ binds normalizable states to the two poles while maintaining an $N$-independent rescaled tunneling splitting across $L \sim N/q$ sites. In standard one-dimensional lattices, these two properties pull in opposite directions. Opening a bulk energy gap localizes boundary states exponentially, which suppresses end-to-end hybridization as $e^{-L/\xi}$ and freezes out macroscopic tunneling. Closing the gap restores transport, yet ordinarily dissolves boundary states into the bulk continuum, as occurs for two-axis twisting at $q = 2$. Splitting the hopping product in Eq.~\eqref{eq:Heff_doublet} across an equatorial bond $2m_* \approx M$ shows how $H_q$ escapes this trade-off through $\widehat{E}_2 = g_{2m_*} |\langle 2m_*|\mathcal{L}\rangle| |\langle 2m_* + 1|\mathcal{R}\rangle|$. Each polar tail decays to $O(N^{-q/4})$ at the equator so its bulk density vanishes as $N^{-q/2}$, whereas the equatorial hopping grows as $g_{2m_*} \sim N^{q/2}$ and cancels every power of $N$ in their product. Confirming this cancellation, Appendix~\ref{app:effective} proves that the exact doublet splitting $2E_1$ remains of order unity as $N \to \infty$.

Viewed as a synthetic lattice~\cite{Cai2021}, the Dicke chain achieves this compensation by sitting naturally at a massless topological critical point~\cite{Verresen2018}. Because all hoppings $g_\ell$ are real, complex conjugation $\mathcal{K}$ in the Dicke basis acts as an effective time-reversal symmetry with $\mathcal{K}^2 = +1$. Combined with $\Gamma$ in Eq.~\eqref{eq:chiral_op}, the antiunitary particle-hole operator $\mathcal{C} = \Gamma\mathcal{K}$ satisfies $\{\mathcal{C}, \widetilde{H}_q\} = 0$ and $\mathcal{C}^2 = +1$, placing $\widetilde{H}_q$ in the Altland-Zirnbauer class BDI~\cite{Chiu2016}. Grouping sites $|2n\rangle$ and $|2n+1\rangle$ into unit cell $n$ casts $\widetilde{H}_q$ as an inhomogeneous SSH chain~\cite{SSH1979} and rewrites Eq.~\eqref{eq:zero_recurrence} as $|c_{2n}/c_0| = e^{-\mathcal{D}_n}$ in terms of the cumulative dimerization
\begin{equation}
  \mathcal{D}_n = \sum_{j=0}^{n-1} \ln\frac{g_{2j+1}}{g_{2j}} \simeq \frac{q}{4}\ln n + O(1).
  \label{eq:cumulative_dimerization}
\end{equation}
\begin{figure}[t]
  \centering
  \includegraphics[width=\columnwidth]{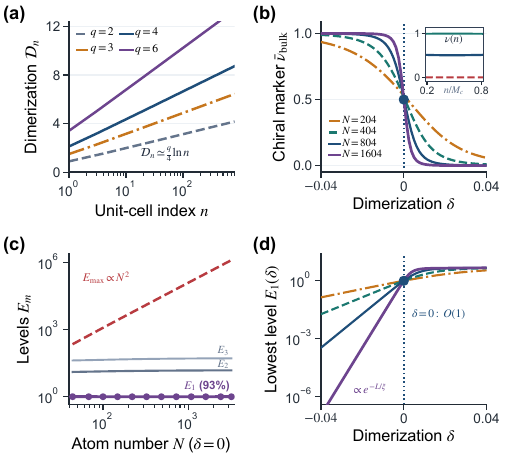}
  \caption{Topological criticality and spectral scale separation of the Dicke chain. (a)~Cumulative dimerization $\mathcal{D}_n$ [Eq.~\eqref{eq:cumulative_dimerization}] versus unit-cell index $n$ for $q = 2, 3, 4$, and $6$. (b)~Bulk chiral winding marker $\bar{\nu}_{\mathrm{bulk}}$ [Eq.~\eqref{eq:app_marker}] of $\widetilde{H}_4$ ($r = 4$) across the staggered-dimerization family $g_{2n}(\delta) = e^\delta g_{2n}$, $g_{2n+1}(\delta) = e^{-\delta} g_{2n+1}$ for $N = 204, 404, 804$, and $1604$. The inset shows the spatial profile $\nu(n)$ at $N = 1604$ for $\delta = -0.03$ (green), $0$ (blue), and $+0.03$ (red dashed). (c)~Lowest positive rescaled eigenvalues $E_1, E_2, E_3$ and band edge $E_{\max}$ of $\widetilde{H}_4$ ($\delta = 0$, $r = 4$) as functions of $N$; the pair $\pm E_1$ carries $93\%$ of the initial polar state. (d)~Lowest positive eigenvalue $E_1(\delta)$ versus $\delta$ ($q = 4$, $r = 4$) for the system sizes of (b). The vertical dotted line in (b) and (d) marks the undeformed spin Hamiltonian $\delta = 0$.}
  \label{fig:topology}
\end{figure}
In a uniformly dimerized SSH chain with constant bond ratio $g_{2j+1}/g_{2j} > 1$, $\mathcal{D}_n$ grows linearly with $n$ and produces exponentially localized edge modes. In inhomogeneous SSH models where intracell and intercell bonds follow two distinct curves that cross in the bulk~\cite{Mi2025,Parez2026}, a staggered dimerization changes sign across the crossing and traps a zero mode at an internal domain wall. Here $g_{2j}$ and $g_{2j+1}$ sample a single smooth arch $g(\ell)$. Because $\ln(g_{2j+1}/g_{2j}) \simeq \frac{1}{2}\ln[g(2j+2)/g(2j)]$, the sum $\mathcal{D}_n \simeq \frac{1}{2}\ln[g(2n)/g_0]$ records only the logarithmic growth of the local hopping scale rather than a sublattice-staggered mass. That logarithmic growth converts $e^{-\mathcal{D}_n}$ into the power-law tail $n^{-q/4}$ [Fig.~\ref{fig:topology}(a)] and allows sublattice $B$ to localize symmetrically at the opposite pole.

A continuum expansion near $E = 0$ across the slowly varying interior $1 \ll \ell \ll L$ makes this massless structure explicit. Factoring out the rapid sublattice sign via $c_{2n} = (-1)^n \psi_A(2n)$ and $c_{2n+1} = (-1)^n \psi_B(2n+1)$ reduces the lattice eigenvalue problem at long wavelengths to the massless one-dimensional Dirac Hamiltonian (Appendix~\ref{app:topology})
\begin{equation}
  \widetilde{H}_{\mathrm{Dirac}} = i\sigma_y \left[ 2g(\ell)\partial_\ell + g'(\ell) \right],
  \label{eq:H_dirac}
\end{equation}
acting on $[\psi_A(\ell), \psi_B(\ell)]^T$. Here $g'(\ell) = dg/d\ell$ ensures Hermiticity for the position-dependent velocity $v(\ell) = 2g(\ell)$~\cite{Morice2022} and absorbs the local bond slope $g_{2n+1} - g_{2n} \simeq g'(2n)$, leaving no $\sigma_x$ Dirac mass in Eq.~\eqref{eq:H_dirac}. Zero-energy solutions obey $|\psi_{A,B}(\ell)|^2 \propto 1/v(\ell)$~\cite{Morice2022}, concentrating probability near the low-velocity poles and repelling it from the fast equator. While the discrete first bond $g_0 \to \sqrt{q!}$ regularizes $\ell = 0$, superlinear acceleration $v(\ell) \propto \ell^{q/2}$ makes the interior norm integral $\int^\infty d\ell / v(\ell)$ converge whenever $q \ge 3$, matching the continuum tail of the polar dwell time $\mathcal{T}_a$. Rescaling $\tilde{\psi}_{A,B} = \sqrt{g(\ell)}\,\psi_{A,B}$ and changing to the transit-time coordinate $du = d\ell / v(\ell)$ maps Eq.~\eqref{eq:H_dirac} onto a uniform massless Dirac particle $i\sigma_y\partial_u$ inside a box of finite total transit time $\int_0^L d\ell / v(\ell) \sim O(1)$, explaining why the massless chain hosts discrete $O(1)$ low-lying levels.

To locate $\widetilde{H}_q$ within the surrounding BDI phase diagram, we introduce a diagnostic staggered deformation $g_{2n}(\delta) = e^{\delta} g_{2n}$ and $g_{2n+1}(\delta) = e^{-\delta} g_{2n+1}$, illustrated in Figs.~\ref{fig:topology}(b)--\ref{fig:topology}(d) for the mirror doublet $q = 4$, $r = 4$. Nonzero $\delta$ introduces a staggered Dirac mass $2\delta\, g(\ell)\sigma_x$ in Eq.~\eqref{eq:H_dirac} and shifts $\mathcal{D}_n(\delta) = \mathcal{D}_n(0) - 2\delta n$. Averaged over the chain interior, the real-space chiral winding marker $\bar{\nu}_{\mathrm{bulk}}$~\cite{MondragonShem2014} sharpens with increasing $N$ from $1$ in the $\delta < 0$ topological phase to $0$ in the $\delta > 0$ trivial phase. At the undeformed spin Hamiltonian $\delta = 0$, it approaches $1/2$ [Fig.~\ref{fig:topology}(b); Appendix~\ref{app:topology}]. Normalized by the equatorial band edge $E_{\max} \propto N^{q/2}$, the critical spectrum is gapless in the thermodynamic limit, $E_1 / E_{\max} \propto N^{-q/2} \to 0$, while the finite total transit time quantizes the rescaled polar levels $E_1, E_2, E_3$ onto discrete $O(1)$ plateaus that retain $93\%$ of the initial state in $\pm E_1$ [Fig.~\ref{fig:topology}(c)]. Across $\delta$, the lowest level $E_1(\delta)$ decays exponentially as $e^{-|\delta|L}$ for $\delta<0$ (Appendix~\ref{app:effective}) yet saturates at an $O(1)$ plateau for $\delta>0$ [Fig.~\ref{fig:topology}(d)].

\begin{figure}[t]
  \centering
  \includegraphics[width=\columnwidth]{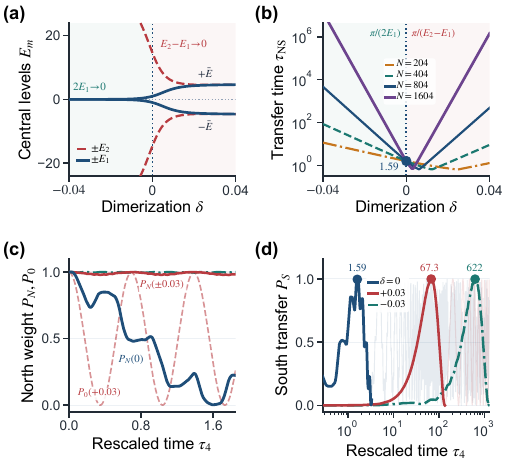}
  \caption{Partner switching and inter-pole transport freeze-out across the BDI transition ($q = 4$, $r = 4$). (a)~Central rescaled levels $\pm E_1(\delta)$ (blue solid) and $\pm E_2(\delta)$ (red dashed) at $N = 804$, where $\bar{E} = (E_1 + E_2)/2$. (b)~Inter-pole transfer time $\tau_{\mathrm{NS}}(\delta) = \pi / \min[2E_1(\delta),\, E_2(\delta) - E_1(\delta)]$ for $N = 204, 404, 804$, and $1604$; the blue circle marks $\tau_{\mathrm{NS}}(0) = 1.59$ at $\delta = 0$. (c)~Short-time northern polar weight $P_N(\tau_4) = \sum_{\ell=0}^9 |c_\ell(\tau_4)|^2$ at $N = 804$ for $\delta = 0$ (blue solid), $+0.03$ (red solid), and $-0.03$ (green dash-dotted), alongside the bare north-pole occupation $P_0(\tau_4) = |c_0(\tau_4)|^2$ at $\delta = +0.03$ (light red dashed). (d)~Southern-hemisphere population $P_S(\tau_4) = \sum_{\ell = D/2}^L |c_\ell(\tau_4)|^2$ at $N = 804$ on a logarithmic time axis for $\delta = 0$, $+0.03$, and $-0.03$; filled circles mark the spectral transfer times $\tau_{\mathrm{NS}}$ from (b), and faint curves continue past the first cycle.}
  \label{fig:transport}
\end{figure}

A finite $E_1(\delta)$ on the trivial side $\delta > 0$ might seem to permit rapid transport, yet inter-pole tunneling freezes out exponentially on both sides of $\delta = 0$ (Fig.~\ref{fig:transport}). In the continuum Hamiltonian~\eqref{eq:H_dirac}, any $\delta \ne 0$ generates a position-dependent Dirac mass $2\delta\, g(\ell)$ that stays $O(|\delta|)$ near the poles while growing to $O(|\delta|N^{q/2})$ across the equator, erecting an extensive mass barrier between the two polar wells. In the discrete spectrum, crossing $\delta = 0$ switches how the four central levels pair [Fig.~\ref{fig:transport}(a)]. On the topological side $\delta < 0$, the edge modes remain isolated near zero energy with splitting $2E_1(\delta) \propto e^{-L/\xi}$, delaying inter-pole transfer to $\tau_{\mathrm{NS}} = \pi/(2E_1)$. For $\delta > 0$, intracell dimerization lifts the polar modes to finite energy: when the two poles are decoupled, each polar well binds a local pair $\pm\bar{E}$ at $\bar{E} = (E_1 + E_2)/2 \sim O(1)$. Weak tunneling through the equatorial barrier splits the northern and southern $+\bar{E}$ states into mirror-even and mirror-odd combinations separated by $E_2(\delta) - E_1(\delta) \propto e^{-L/\xi}$, and splits the $-\bar{E}$ pair symmetrically.
At $N = 804$ and $\delta = +0.03$, this four-level subspace carries $99.9\%$ of $|0\rangle$ and separates the evolution into two timescales. Within the north polar well, interference between $+\bar{E}$ and $-\bar{E}$ empties the bare site $|0\rangle$ at $\tau_4 \simeq \pi/(2\bar{E}) \approx 0.35$, while the equatorial barrier confines nearly $98\%$ of the probability to the first ten northern sites [Fig.~\ref{fig:transport}(c)]. Macroscopic transfer to the south pole awaits a $\pi$ relative phase between the mirror doublet and occurs at $\tau_{\mathrm{NS}} = \pi/(E_2 - E_1)$. Detuning from $\delta = 0$ to $\delta = +0.03$ or $-0.03$ thus stretches $\tau_{\mathrm{NS}}$ from $1.59$ to $67.3$ or $622$ [Fig.~\ref{fig:transport}(d)], and both off-critical branches diverge exponentially with $N$ [Fig.~\ref{fig:transport}(b)]. BDI criticality thus plays a structural role beyond inhomogeneous hopping velocity alone: while the superlinear arch $v(\ell) = 2g(\ell)$ provides polar confinement and a finite transit time, chiral symmetry $\Gamma$ eliminates $O(1)$ zero-point detunings between asymmetric polar wells whenever $s \ne 0$ (and pins the exact odd-$D$ zero mode), and criticality $\delta = 0$ prevents the diverging equatorial energy scale from opening an extensive Dirac mass barrier.

\section{Pulse Synthesis and Readout}
\label{sec:synthesis}

\subsection{Echo synthesis of quartic spin squeezing}
\label{subsec:synthesis_c4}

\begin{figure*}[t]
  \centering
  \includegraphics[width=\textwidth]{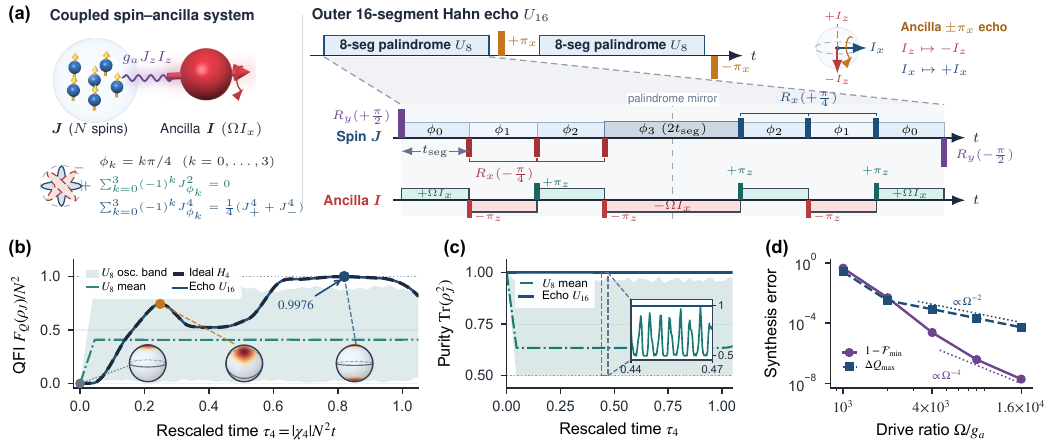}
  \caption{Pulse synthesis of quartic spin squeezing $H_4$ in a coupled spin system. (a)~Synthesis protocol for an $N$-spin ensemble $\bm{J}$ Ising-coupled to a driven ancilla $\bm{I}$. Left: four-angle equatorial filter ($\phi_k = k\pi/4$) canceling quadratic terms. Upper right: outer 16-segment echo $U_{16}$ using ancilla $\pm\pi_x$ pulses to flip $I_z \mapsto -I_z$ while preserving $I_x$. Lower right: 8-segment palindrome $U_8$ with merged bipolar $R_x(\mp\pi/4)$ rotations and ancilla $\pm\pi_z$ phase switches. (b)~Normalized maximal collective-spin Fisher information $F_Q(\rho_J)/N^2 \equiv \max_{\bm{n}} F_Q[\rho_J, J_{\bm{n}}]/N^2$ for $\rho_J = \mathrm{Tr}_I(|\Psi\rangle\langle\Psi|)$ at $N = 404$, $I = 1/2$, $n_d = 1$, and $\Omega / g_a = 4000$. The blue solid curve ($U_{16}$) is compared against ideal $H_4$ evolution (black dashed) and the oscillation band and running mean of $U_8$ (shaded green and dash-dotted); inset spheres show representative Husimi-$Q$ distributions ($N = 20$) at $\tau_4 = 0$, saddle escape, and the polar cat peak. (c)~Reduced spin purity $\mathrm{Tr}(\rho_J^2)$ for the same parameters. The inset resolves spin-ancilla oscillations under $U_8$ over $\tau_4 \in [0.44, 0.47]$. (d)~Maximum state infidelity $1 - \mathcal{F}_{\min} = 1 - \min_{\tau_4}\langle\psi_{\mathrm{ideal}}|\rho_J|\psi_{\mathrm{ideal}}\rangle$ (circles) and normalized QFI deviation $\Delta Q_{\max} = \max_{\tau_4}|[F_Q(\rho_J) - F_Q^{\mathrm{ideal}}]/N^2|$ (squares) of $U_{16}$ over $0 \le \tau_4 \le 1.05$ versus drive ratio $\Omega / g_a$, with $F_Q^{\mathrm{ideal}} \equiv \max_{\bm{n}} F_Q[|\psi_{\mathrm{ideal}}\rangle, J_{\bm{n}}]$; dotted lines indicate $\Omega^{-4}$ and $\Omega^{-2}$ power laws.}
  \label{fig:synthesis}
\end{figure*}

Sections~\ref{sec:effective} and \ref{sec:topology} established that raising the interaction order to $q \ge 4$ suppresses excited-mode modulations and turns polar quench dynamics in the even-site classes into clean two-level cat oscillations. Although three- and four-body spin couplings have been realized via multiphoton processes in trapped ions~\cite{Katz2023} and cavity QED~\cite{Luo2025,ZhangPRR2026}, or engineered at cubic order via Floquet-driven one-axis twisting~\cite{ZhangXYZ2024}, most quantum platforms natively provide only two-body spin interactions. Whether pure quartic squeezing $H_4$ can be synthesized from two-body interactions and collective rotation pulses, and at what physical timescale cost, therefore determines how these higher-order boundary dynamics translate into experiment. To address both questions, we consider a coupled spin system consisting of the collective spin $\bm{J}$ and a driven auxiliary spin $\bm{I}$ of length $I$~\cite{Jacobs2009,Huang2023} under the static spin-ancilla Hamiltonian
\begin{equation}
  H_{\mathrm{sa}} = \Omega I_x + g_a J_z I_z,
  \label{eq:H_sa}
\end{equation}
with transverse Rabi frequency $\Omega > 0$ and Ising coupling $g_a$. In the dispersive regime $|g_a| J / \Omega \ll 1$, the tilted field dresses the ancilla precession frequency to $\sqrt{\Omega^2 + g_a^2 J_z^2} = \Omega + \frac{g_a^2}{2\Omega}J_z^2 - \frac{g_a^4}{8\Omega^3}J_z^4 + \cdots$. The nonlinear curvature of this dressed spectrum induces a quartic $J_z^4$ interaction, albeit buried beneath a much stronger quadratic $J_z^2$ background.

Isolating pure quartic squeezing $H_4 = \chi_4(J_+^4 + J_-^4)$ from this longitudinal nonlinearity requires both rotating the interaction into the equatorial plane and canceling the $J_z^2$ background. A discrete Fourier filter over the equatorial projections $J_\phi = J_x\cos\phi + J_y\sin\phi$ accomplishes both tasks at once. Stepping across the four angles $\phi_k = k\pi/4$ ($k = 0, 1, 2, 3$) with alternating signs cancels all quadratic terms identically while extracting the four-spin ladder operators [Fig.~\ref{fig:synthesis}(a)],
\begin{equation}
  \sum_{k=0}^3 (-1)^k J_{\phi_k}^4 = \frac{1}{4}\left( J_+^4 + J_-^4 \right), \quad
  \sum_{k=0}^3 (-1)^k J_{\phi_k}^2 = 0.
  \label{eq:fourier_identity}
\end{equation}

To sample these four angles with alternating signs, we prepare the ancilla in its $+x$ eigenstate $|+I\rangle_x$ satisfying $I_x |+I\rangle_x = I |+I\rangle_x$ and combine toggling-frame rotations with spin echoes~\cite{Choi2020}. Framing segment $k$ by the collective rotation $U_{\mathrm{rot}}(\phi_k) = R_y(\pi/2) R_z(-\phi_k)$ maps $U_{\mathrm{rot}}^\dagger(\phi_k) J_z U_{\mathrm{rot}}(\phi_k) = -J_{\phi_k}$. Between segments, alternating ancilla $\mp\pi_z$ pulses $R_z^{(I)}(\mp\pi) = e^{\pm i\pi I_z}$ leave $I_z$ unchanged while flipping the static drive into the toggling-frame square wave $(-1)^k \Omega I_x$ [lower track of Fig.~\ref{fig:synthesis}(a)]. Segment $k$ is then governed by $H_k = (-1)^k \Omega I_x - g_a J_{\phi_k} I_z$. Because $H_k$ switches abruptly between discrete directions rather than ramping adiabatically, the ancilla precesses around the tilted field $((-1)^k\Omega, 0, -g_a J_{\phi_k})$ at rate $\sqrt{\Omega^2 + g_a^2 J_{\phi_k}^2}$. Setting the segment duration to $t_{\mathrm{seg}} = 2\pi n_d / \Omega$ for integer $n_d \ge 1$ closes the bare drive precession after $n_d$ full turns. Up to the global spinor phase $(-1)^{2 I n_d}$, each segment evolves as $e^{-i t_{\mathrm{seg}} \overline{H}_k}$ with effective generator
\begin{equation}
  \begin{split}
    \overline{H}_k &= \left( 1 - \frac{\Omega}{\sqrt{\Omega^2 + g_a^2 J_{\phi_k}^2}} \right) \left[ (-1)^k \Omega I_x - g_a J_{\phi_k} I_z \right] \\
    &= (-1)^k \frac{g_a^2}{2\Omega} J_{\phi_k}^2 I_x - \frac{g_a^3}{2\Omega^2} J_{\phi_k}^3 I_z \\
    &\quad - (-1)^k \frac{3g_a^4}{8\Omega^3} J_{\phi_k}^4 I_x + \frac{3g_a^5}{8\Omega^4} J_{\phi_k}^5 I_z + O\!\left(\frac{g_a^6}{\Omega^5}\right),
  \end{split}
  \label{eq:Hk_series}
\end{equation}
as derived in Appendix~\ref{app:synthesis}. Compared with adiabatic eigenstate following, sudden switching triples the quartic $I_x$ coefficient while introducing non-alternating odd powers $J_{\phi_k}^3 I_z$ and $J_{\phi_k}^5 I_z$.

A four-segment cycle $U_4 = e^{-i t_{\mathrm{seg}}\overline{H}_3}\cdots e^{-i t_{\mathrm{seg}}\overline{H}_0}$ cancels the average quadratic term via Eq.~\eqref{eq:fourier_identity}, yet two coherent error channels still prevent cat-state formation. First, noncommuting quadratic terms at different angles generate Baker-Campbell-Hausdorff cross-commutators $[\overline{H}_k, \overline{H}_\ell]$. Their cycle average produces an odd-parity diagonal detuning of order $g_a^4 t_{\mathrm{seg}} / \Omega^2 \propto g_a^4 / \Omega^3$ that breaks chiral symmetry and competes directly with $H_4$ (Appendix~\ref{app:synthesis}). Appending the reversed sequence $(3, 2, 1, 0)$ forms the 8-segment palindrome $U_8$ of duration $8 t_{\mathrm{seg}}$ [lower right of Fig.~\ref{fig:synthesis}(a)]. Through $R_y(\pi/2) R_z(\mp\pi/4) R_y(-\pi/2) = R_x(\mp\pi/4)$, adjacent collective rotations merge into single bipolar $R_x(\mp\pi/4)$ pulses paired with ancilla $R_z^{(I)}(\mp\pi)$ flips at the six angle switches and framed by outer $R_y(\pm\pi/2)$ pulses. Meanwhile, the central $k = 3$ pair merges into one uninterrupted $2 t_{\mathrm{seg}}$ window, and cycle symmetrization eliminates all first-order Magnus time-ordering errors identically.

Second, the cubic and quintic $I_z$ terms in Eq.~\eqref{eq:Hk_series} carry no $(-1)^k$ sign and accumulate across $U_8$. Because $I_z |+I\rangle_x$ lowers the ancilla projection from $m_x = I$ to $I - 1$, these odd-order couplings entangle $\bm{J}$ with $\bm{I}$ and turn the reduced state $\rho_J = \mathrm{Tr}_I(|\Psi\rangle\langle\Psi|)$ into a mixed state. Under $U_8$ alone, the purity $\mathrm{Tr}(\rho_J^2)$ drops to $0.50$. Correspondingly, the maximal collective-spin quantum Fisher information $F_Q(\rho_J) \equiv \max_{\bm{n}} F_Q[\rho_J, J_{\bm{n}}]$, evaluated via the symmetric logarithmic derivative to exclude classical spin-ancilla correlations, falls well short of the Heisenberg limit [Figs.~\ref{fig:synthesis}(b) and \ref{fig:synthesis}(c)]. Raising $\Omega$ cannot suppress this channel efficiently because the $\Omega^{-3}$ quartic coupling decays faster than the $\Omega^{-2}$ cubic error. Instead, we exploit their orthogonal ancilla operators, since the quartic term carries $I_x$ whereas the odd-order errors carry $I_z$. Opposite ancilla $\pm\pi_x$ pulses $R_x^{(I)}(\pm\pi) = e^{\mp i\pi I_x}$ preserve $I_x$ while flipping $I_z \mapsto -I_z$ [upper right of Fig.~\ref{fig:synthesis}(a)]. Conjugating a second $U_8$ block by this echo pair forms the 16-segment supercycle
\begin{equation}
  U_{16}(16 t_{\mathrm{seg}}) = R_x^{(I)}(-\pi)\, U_8(8 t_{\mathrm{seg}})\, R_x^{(I)}(\pi)\, U_8(8 t_{\mathrm{seg}}),
  \label{eq:U16_def}
\end{equation}
which cancels both the $g_a^3/\Omega^2$ and $g_a^5/\Omega^4$ entangling terms while doubling the quartic interaction. Up to the global scalar phase, $U_{16}(16 t_{\mathrm{seg}}) = \exp(-i\, 16 t_{\mathrm{seg}} H_{\mathrm{eff},16})$ is governed by
\begin{equation}
  H_{\mathrm{eff},16} = -\frac{3 g_a^4}{128\Omega^3}\left( J_+^4 + J_-^4 \right) I_x + O\!\left(\frac{g_a^6}{\Omega^5}\right).
  \label{eq:Heff_16}
\end{equation}

Acting on $|J, J\rangle \otimes |+I\rangle_x$, Eq.~\eqref{eq:Heff_16} realizes $H_4 = \chi_4(J_+^4 + J_-^4)$ with $\chi_4 = -3 I g_a^4 / (128\Omega^3)$, whose sign maps to $\chi_4 > 0$ under $R_z(\pi/4)$. Exact stroboscopic simulations in the full $(N+1)(2I+1)$-dimensional Hilbert space for $N = 404$, $I = 1/2$, and $n_d = 1$ confirm this cancellation hierarchy without ancilla resetting or perturbative truncation (Appendix~\ref{app:synthesis}). At $\Omega / g_a = 4000$, where $|g_a|J/\Omega \approx 0.05$, $U_{16}$ keeps $\mathrm{Tr}(\rho_J^2) > 1 - 3 \times 10^{-9}$ throughout $0 \le \tau_4 \le 1.05$. The reduced spin state tracks ideal $H_4$ dynamics from four-pronged saddle escape near $\tau_4 \approx 0.25$ to the polar cat peak $F_Q(\rho_J)/N^2 = 0.9976$ near $\tau_4 \approx 0.82$ with fidelity above $0.99997$ [Figs.~\ref{fig:synthesis}(b) and \ref{fig:synthesis}(c)]. Reaching fixed $\tau_4$ requires physical duration $t \propto |\chi_4|^{-1} \propto \Omega^3$, so the residual $O(g_a^6/\Omega^5)$ generator integrates to an $O(\Omega^{-2})$ phase error. Consequently, beyond a pre-asymptotic crossover below $\Omega / g_a \approx 4 \times 10^3$, the maximum normalized QFI deviation $\Delta Q_{\max}$ falls as $\Omega^{-2}$ and the state infidelity $1 - \mathcal{F}_{\min}$ falls as $\Omega^{-4}$ [Fig.~\ref{fig:synthesis}(d)].

\begin{figure}[t]
  \centering
  \includegraphics[width=\columnwidth]{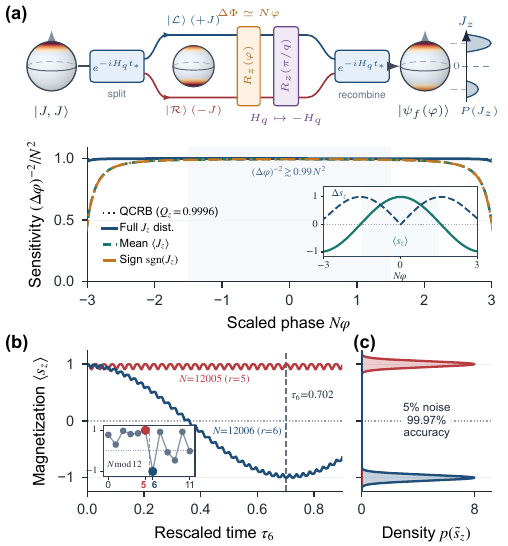}
  \caption{Time-reversal magnetization readout and single-atom spin amplification. (a)~Top: two-arm polar-cat Loschmidt interferometer [Eq.~\eqref{eq:TR_echo}] illustrated at bias $N\varphi = 1.20$. Bottom: normalized phase sensitivity $(\Delta\varphi)^{-2}/N^2$ versus $N\varphi$ at $q = 4$ and $N = 4004$ ($\tau_* = 0.799$, $Q_z = 0.9996$) for the quantum Cram\'er-Rao bound (dotted), full $J_z$ distribution (blue solid), mean magnetization $\langle J_z \rangle$ (green dashed), and hemisphere sign $\mathrm{sgn}(J_z)$ (orange dash-dotted). Shading indicates $|N\varphi| \le 1.5$, and the inset plots $\langle s_z \rangle$ and $\Delta s_z$ versus $N\varphi$. (b)~Magnetization $\langle s_z(\tau_6) \rangle$ at $q = 6$ for $N = 12005$ ($r = 5$, red) and $N = 12006$ ($r = 6$, blue) versus common rescaled time $\tau_6 = |\chi_6|N_{\mathrm{ref}}^3 t$ ($N_{\mathrm{ref}} = 12005.5$). The inset shows $\langle s_z \rangle$ at $\tau_6 = 0.702$ across a full period $N \bmod 12$ ($N = 12000\text{--}12011$). (c)~Noisy readout density $p(\tilde{s}_z)$ ($\tilde{s}_z = 2J_z / N_{\mathrm{ref}}$) at $\tau_6 = 0.702$ obtained by convolving the exact Dicke distributions of (b) with Gaussian detector noise of width $\sigma = 0.05$.}
  \label{fig:readout}
\end{figure}

Beyond this $q = 4$ demonstration, Eq.~\eqref{eq:Heff_16} exposes a structural \emph{perturbative-order dilemma} whenever high-order $q$-body couplings are mediated off-resonantly by two-body interactions~\cite{Jordan2008}. An effective $q$-body process emerges only at order $\eta^{q-1}$ in a small expansion parameter $\eta \ll 1$, weakening the target rate as $\eta^{q-1}$. Meanwhile, lower-order terms remain stronger by up to $\eta^{-(q-2)}$, so uncompensated pulse imperfections readily exceed the polar gap. How ensemble size enters $\eta$ further distinguishes single-ancilla and cavity-mediated architectures. For a single ancilla coupled to $|J_{\phi_k}| \le N/2$, convergence across the equatorial bulk requires $\eta = |g_a|N/(2\Omega) \ll 1$ and scales $|\chi_4| \propto |g_a|\eta^3 N^{-3}$. Although the classical equatorial rate $|\chi_4|N^3 \propto |g_a|\eta^3$ remains $N$-independent, polar bottleneck suppression by $r_\perp^2 \sim N^{-1}$ [Eq.~\eqref{eq:tfan}] reduces the polar tunneling rate to $|\chi_4|N^2 \propto |g_a|\eta^3 / N$ and stretches the physical cat-state time to $t_* \propto N / (|g_a|\eta^3)$. The required supercycle count scales as $M_{\mathrm{cyc}}\propto N^2/\eta^4$ at fixed $n_d$ and $I$, reaching $\sim 10^9$ ($g_a t_* \approx 2.7 \times 10^7$) at $N=404$ [Fig.~\ref{fig:synthesis}(b)]. In cavity-mediated multiphoton schemes~\cite{Luo2025,ZhangPRR2026}, collective bosonic enhancement absorbs the explicit $N$ growth of the preparation time at fixed dispersive ratios, allowing cubic squeezing ($q = 3$) to retain an $O(N)$ speedup over two-body OAT cat revivals~\cite{ZhangPRR2026}. Pushing to higher orders $q \ge 4$ nevertheless brings no further $N$-scaling gain while incurring additional powers of the small dispersive parameter from higher-order virtual transitions. Our $H_4$ echo sequence therefore serves as a Hamiltonian-engineering proof of principle for small-$N$ ensembles---for $N=4$ at $\Omega/|g_a|=8.5$ ($I=1/2$, $n_d=1$), the echo tracks ideal $H_4$ evolution with stroboscopic fidelity above $0.99$ throughout $0\le\tau_4\le1.05$ and reaches a phase-optimized GHZ fidelity of $0.9996$ after 154 supercycles---whereas fast large-$N$ cat-state generation points toward platforms with stronger native nonlinearities or hybrid protocols that combine low-order saddle launch with higher-order boundary reshaping.

\subsection{Time-reversal magnetization readout}
\label{subsec:readout}

Direct parity readout of a macroscopic cat state is exponentially sensitive to single-atom detection errors at large $N$~\cite{Pezze2018}. Interaction-based Loschmidt echoes avoid single-particle resolution by converting small phase shifts back into macroscopic population differences~\cite{Davis2016,Macri2016,Nolan2017,Colombo2022}. Here chiral symmetry [Eq.~\eqref{eq:chiral_op}] provides an exact time-reversal operation without inverting the sign of $\chi_q$, because a single collective rotation $R_z(\pi/q)$ satisfies $R_z^\dagger(\pi/q) H_q R_z(\pi/q) = -H_q$~\cite{ZhangPRR2026}. Starting from $|J, J\rangle$, we evolve under $H_q$ for the optimal duration $t_* = \tau_* / (|\chi_q|N^{q/2})$ to split the ensemble into northern and southern polar wave packets. Encoding a phase $\varphi$ via $R_z(\varphi)$, applying $R_z(\pi/q)$, and evolving again under the same static $H_q$ for duration $t_*$ [Fig.~\ref{fig:readout}(a)] produces the output state
\begin{equation}
  |\psi_f(\varphi)\rangle = e^{-i H_q t_*} R_z(\pi/q) R_z(\varphi) e^{-i H_q t_*} |J, J\rangle.
  \label{eq:TR_echo}
\end{equation}
Since $e^{-i H_q t_*} R_z(\pi/q) = R_z(\pi/q) e^{+i H_q t_*}$, Eq.~\eqref{eq:TR_echo} implements an exact Loschmidt echo up to a final $z$ rotation that leaves all $J_z$ probabilities unchanged.

The emergent two-level description explains both why collective magnetization measurements saturate the Heisenberg bound and why this sensitivity spans a broad rescaled phase window. Within the dressed polar doublet $\{|\mathcal{L}\rangle, |\mathcal{R}\rangle\}$, $R_z(\varphi)$ imprints a relative phase $\Delta\Phi \simeq N\varphi$ between the two poles, and the reversed $H_q$ stage recombines them into $|\psi_f(\varphi)\rangle \simeq \cos(N\varphi/2)|\mathcal{L}\rangle - (-1)^M\sin(N\varphi/2)|\mathcal{R}\rangle$ up to a global phase. For nearly antipodal wave packets, the output magnetization mean $\langle s_z(\varphi)\rangle \simeq \cos(N\varphi)$ and projection noise $\Delta s_z(\varphi) \simeq |\sin(N\varphi)|$ vary out of phase [inset of Fig.~\ref{fig:readout}(a)]. In the linear error-propagation sensitivity $(\Delta\varphi)_{\langle J_z \rangle}^{-2} = |\partial_\varphi \langle s_z \rangle|^2 / (\Delta s_z)^2$, the $\sin^2(N\varphi)$ factors cancel across the fringe and extend the continuous $\varphi \to 0$ limit into a wide Heisenberg plateau. For local phase estimation near $|N\varphi| \sim 1$, biasing provides both a finite fringe slope and phase-sign resolution. At $q = 4$ and $N = 4004$, the full $J_z$ distribution, the mean magnetization $\langle J_z \rangle$, and the coarse hemisphere sign $\mathrm{sgn}(J_z)$ all maintain $(\Delta\varphi)^{-2} \gtrsim 0.99\,N^2$ across the shaded window $|N\varphi| \le 1.5$ [Fig.~\ref{fig:readout}(a)].

Finally, the contrast between universal saddle escape and boundary Rabi flopping governs sensitivity to atom-number fluctuations. When $N$ varies across residue classes at a fixed interrogation time, cubic squeezing ($q = 3$) is naturally tolerant near its first peak at $\tau_3 \approx 0.70$. At that early stage, all residue classes still follow the common $N$-independent saddle-escape wave [Fig.~\ref{fig:semiclassical}(b)]. Conversely, in setups with deterministic loading or postselection, the persistent modulo-$2q$ parity switch at $q \ge 4$ enables collective spin amplification of single-particle differences~\cite{Negoro2011}. At $q = 6$ and $\tau_6 = 0.702$, an ensemble of $N = 12005$ atoms falls in the strongly trapped triplet class $r = 5$ ($w_{0,\infty} = 0.987$; Table~\ref{tab:asymptotic}) and remains pinned near the north pole with $\langle s_z \rangle > 0.999$. Adding a single atom ($N = 12006$, $r = 6$) switches the chain to the mirror even-site doublet near its half-Rabi time and transfers the ensemble to the south pole with $\langle s_z \rangle < -0.999$ [Fig.~\ref{fig:readout}(b)]. Even under Gaussian readout noise of width $\sigma = 0.05$ in $\tilde{s}_z = 2J_z / N_{\mathrm{ref}}$, the two output distributions remain cleanly resolved, achieving $99.97\%$ single-shot discrimination accuracy [Fig.~\ref{fig:readout}(c)].

\section{Conclusion}
\label{sec:conclusion}

Generalized spin squeezing $H_q = \chi_q(J_+^q + J_-^q)$ with $q \ge 3$ reveals a mechanism for generating macroscopic quantum coherence distinct from sequential gate circuits, multilevel phase revivals, adiabatic sweeps, and size-specific optimal control. Following a quench from a polar coherent state under a static collective Hamiltonian, the collective slow envelope of an $N$-spin ensemble is governed autonomously by an emergent macroscopic two- or three-level manifold—dressed by $q$-suppressed excited-mode modulations—while retaining exact $N \bmod 2q$ sensitivity in the thermodynamic limit. This behavior provides a clear counterexample to the expectation that large-$N$ collective spin evolution converges to semiclassical mean-field dynamics on entanglement-generating timescales, while establishing a self-adjoint compact-spin counterpart to generalized bosonic squeezing~\cite{Fisher1984,Ashhab2025,Ashhab2026,Fischer2026}. Whereas bosonic squeezing $a^q + a^{\dagger q}$ lacks essential self-adjointness and depends on artificial even or odd Fock cutoffs, the compact Bloch sphere converts polar blowup and cutoff parity into observable macroscopic branches. Even-site chains undergo Rabi oscillations of polar cat states across the sphere, whereas odd-site chains exhibit chiral trapping by an exact zero mode. Microscopically, this few-level structure stems from the intrinsic massless BDI criticality of the occupied Dicke chain. Low group velocity near the poles binds normalizable power-law boundary states without a bulk energy gap, while superlinear hopping growth toward the equator compensates their tail decay to sustain finite rescaled tunneling. The dynamics thus avoid both the bulk delocalization of two-axis twisting at $q = 2$ and the exponential tunneling freeze-out of a gapped topological phase.

At the level of quantum control and metrology, chiral symmetry endows $H_q$ with a built-in time-reversal switch through a single rotation $R_z(\pi/q)$. Collective magnetization measurements alone then approach the Heisenberg limit across a wide rescaled phase window without inverting the coupling constant or resolving single-particle parity. Meanwhile, our 16-segment echo synthesis of $H_4$ in a coupled spin system clarifies both the algebraic reach and the physical scaling limits of higher-order Hamiltonian engineering. Raising the order $q$ sharpens polar localization in Hilbert space and purifies two-level cat oscillations, yet perturbative synthesis from two-body interactions faces the perturbative-order dilemma. The physical polar tunneling rate decays as $\eta^{q-1}$ in the dispersive parameter $\eta \ll 1$ and slows down further with $N$ in single-ancilla architectures. Overcoming this trade-off between interaction order and physical rate motivates platforms with strong native or resonant multibody nonlinearities~\cite{Eriksson2024,Bazavan2026}, alongside hybrid protocols that link rapid equatorial stretching from a quadratic saddle to higher-order polar reshaping.

In open quantum many-body systems, the modulo-$2q$ chain structure endows dissipation itself with pronounced sublattice and sector parity effects~\cite{Groszkowski2022}. Uncontrolled single-atom loss or collective spin jumps push the ensemble into adjacent inequivalent $\mathbb{Z}_q$ subchains, altering boundary weights and even switching the macroscopic dynamics between doublet flopping and triplet zero-mode trapping. Conversely, controlled dissipation engineering can turn chiral trapping into a resource for state preparation. In the mirror odd-site class $N \bmod 2q = 0$, the exact zero mode $|\psi_0\rangle$ is already a balanced polar cat state supported solely on the even sublattice. Introducing selective loss on the odd sublattice~\cite{Poli2015} or operating near the corresponding non-Hermitian exceptional point~\cite{Mi2025} suggests a dissipative route to stabilize this dark cat state without coherent timing control. More broadly, our work shows that massless synthetic lattices combining chiral symmetry with superlinearly growing hoppings can host coherent few-level dynamics between macroscopically distinct quantum states, linking generalized squeezing in quantum optics, topological criticality, and Heisenberg-limited metrology.

\begin{acknowledgments}
We acknowledge the use of AI assistants (OpenAI Codex, Claude Code, Gemini, and DeepSeek) for assistance with literature organization, code debugging, translation, and language editing. All derivations, numerical results, and manuscript text were reviewed and verified by the authors.
\end{acknowledgments}

\section*{Data Availability}
The data and simulation scripts that support the findings of this article are openly available on Zenodo~\cite{ZenodoDataGSS}.

\appendix

\section{Equatorial Isotropy and Optimal Sensing Axis}
\label{app:isotropy}

In this appendix we show that discrete $\mathbb{Z}_q$ symmetry makes $J_z$ the optimal collective phase-sensing generator whenever $Q_z > \frac{1}{3} + \frac{2}{3N}$ for any $q \ge 3$. For a pure state $|\psi(\tau_q)\rangle$ evolved from $|J, J\rangle$ under $H_q$, the quantum Fisher information for collective rotations about a unit vector $\bm{n} = (n_x, n_y, n_z)$ is $F_Q[|\psi\rangle, J_{\bm{n}}] = 4\,\mathrm{Var}(J_{\bm{n}}) = 4\bm{n}^T C \bm{n}$, where $C_{\alpha\beta} = \frac{1}{2}\langle\{J_\alpha, J_\beta\}\rangle - \langle J_\alpha\rangle\langle J_\beta\rangle$ is the collective spin covariance matrix.

Because $|\psi(\tau_q)\rangle$ lies entirely in the Krylov sector $\{|J, J - q\ell\rangle\}_{\ell=0}^L$, operators $J_+^p$ that shift $m$ by $p < q$ have strictly zero expectation value inside this subspace. For every $q \ge 3$, setting $p = 1$ and $p = 2$ enforces $\langle J_+ \rangle = 0$ and $\langle J_+^2 \rangle = 0$, together with $\langle J_+ J_z \rangle = \langle J_z J_+ \rangle = 0$. Consequently, $\langle J_x \rangle = \langle J_y \rangle = 0$, all off-diagonal elements $C_{\alpha\beta}$ ($\alpha \ne \beta$) vanish, and $C_{xx} = C_{yy} = \frac{1}{2}(\langle \bm{J}^2 \rangle - \langle J_z^2 \rangle)$. Using $\langle \bm{J}^2 \rangle = J(J+1)$ and $J = N/2$, the normalized Fisher information along the equator is
\begin{equation}
  Q_\perp \equiv \frac{4 C_{xx}}{N^2} = \frac{1}{2}\left( 1 + \frac{2}{N} - \langle s_z^2 \rangle \right).
  \label{eq:app_Qperp}
\end{equation}
Since $\langle s_z^2 \rangle = Q_z + \langle s_z \rangle^2 \ge Q_z$, we obtain $Q_\perp \le \frac{1}{2}(1 + \frac{2}{N} - Q_z)$. Comparing $Q_z$ against this bound gives $Q_z > Q_\perp$ whenever $Q_z > \frac{1}{3} + \frac{2}{3N}$, so $C_{zz}$ is strictly the largest eigenvalue of $C$ and $J_z$ is the unique optimal collective generator. Moreover, in the trapped triplet classes of Sec.~\ref{subsec:thermodynamic_limit} where $P_0(\tau_q) \ge p_{\min} > 1/2$, $\langle s_z^2(\tau_q)\rangle \ge P_0(\tau_q)$ yields $Q_\perp(\tau_q) \le \frac{1}{2}(1 - p_{\min}) + \frac{1}{N} < \frac{1}{4} + \frac{1}{N}$. Chiral trapping thus bounds $F_Q$ strictly below the Heisenberg limit $N^2$ along every collective spin axis.

\section{Feshbach-Schur Elimination and Effective Boundary Hamiltonians}
\label{app:effective}

Starting from Eq.~\eqref{eq:feshbach_schur} of the main text, we derive the bare and renormalized boundary Hamiltonians of Sec.~\ref{subsec:boundary_effective} and relate them to Schrieffer-Wolff perturbation theory.

\emph{Even-site chains.}---For $D = 2M + 2$ and $L = 2M + 1$, removing $|0\rangle$ and $|L\rangle$ leaves the $2M$-site interior Hamiltonian $\widetilde{H}_{\mathrm{int}} = \sum_{\ell=1}^{2M-1} g_\ell(|\ell+1\rangle\langle\ell| + \mathrm{H.c.})$. To evaluate $\widetilde{H}_{\mathrm{int}}^{-1}|1\rangle$, let $|w\rangle = \sum_{\ell=1}^{2M} w_\ell|\ell\rangle$ solve $\widetilde{H}_{\mathrm{int}}|w\rangle = |1\rangle$. At the rightmost interior site $\ell = 2M$, the condition $\langle 2M|\widetilde{H}_{\mathrm{int}}|w\rangle = g_{2M-1}w_{2M-1} = 0$ forces $w_{2M-1} = 0$, and iterating $g_{2j-1}w_{2j-1} + g_{2j}w_{2j+1} = 0$ inward sets $w_{2j-1} = 0$ on all odd interior sites. On the even interior sites, $\langle 1|\widetilde{H}_{\mathrm{int}}|w\rangle = g_1 w_2 = 1$ fixes $w_2 = 1/g_1$, while $\langle 2j+1|\widetilde{H}_{\mathrm{int}}|w\rangle = g_{2j}w_{2j} + g_{2j+1}w_{2j+2} = 0$ for $1 \le j \le M-1$ gives
\begin{equation}
  w_{2j} = \langle 2j | \widetilde{H}_{\mathrm{int}}^{-1} | 1 \rangle = \frac{(-1)^{j-1}}{g_{2j-1}} \prod_{i=1}^{j-1} \frac{g_{2i}}{g_{2i-1}}.
  \label{eq:app_w2j}
\end{equation}
Because $w_1 = 0$, we have $\langle 1|\widetilde{H}_{\mathrm{int}}^{-1}|1\rangle = 0$, and the same inward recurrence from the south end gives $\langle 2M|\widetilde{H}_{\mathrm{int}}^{-1}|2M\rangle = 0$. Thus $H_{\mathrm{eff}}(0) = -V\widetilde{H}_{\mathrm{int}}^{-1}V^\dagger$ has strictly zero diagonal elements for every remainder $s$, while setting $j = M$ in Eq.~\eqref{eq:app_w2j} yields the bare tunneling amplitude
\begin{equation}
  \varepsilon_0 = -g_0 g_{2M} w_{2M} = (-1)^M \frac{\prod_{j=0}^M g_{2j}}{\prod_{j=0}^{M-1} g_{2j+1}}.
  \label{eq:app_eps0}
\end{equation}

Dressing $|0\rangle$ with its $E = 0$ interior tail defines $|u_L\rangle = |0\rangle - g_0\widetilde{H}_{\mathrm{int}}^{-1}|1\rangle = \sum_{n=0}^M \alpha_n|2n\rangle$ on sublattice $A$, with $\alpha_0 = 1$ and $\alpha_n = -g_0 w_{2n} = (-1)^n\prod_{j=0}^{n-1}(g_{2j}/g_{2j+1})$ as in Eq.~\eqref{eq:zero_recurrence}. Its norm squared is $Z_L = \langle u_L|u_L\rangle = 1 + g_0^2\langle 1|\widetilde{H}_{\mathrm{int}}^{-2}|1\rangle = \sum_{n=0}^M \alpha_n^2$. An analogous recurrence from $|L\rangle$ defines $|u_R\rangle = \sum_{n=0}^M \beta_n|L - 2n\rangle$ on sublattice $B$ with $\beta_0 = 1$, $\beta_n = (-1)^n\prod_{j=0}^{n-1}(g_{L-1-2j}/g_{L-2-2j})$, and norm squared $Z_R = \sum_{n=0}^M \beta_n^2$. Expanding $(E - \widetilde{H}_{\mathrm{int}})^{-1} = -\widetilde{H}_{\mathrm{int}}^{-1} - E\,\widetilde{H}_{\mathrm{int}}^{-2} + O(E^2)$ in Eq.~\eqref{eq:feshbach_schur} shows directly how $Z_{L,R}$ renormalize the splitting. Since $\widetilde{H}_{\mathrm{int}}^{-2}$ preserves sublattice parity whereas $|1\rangle \in B$ and $|2M\rangle \in A$, the off-diagonal derivative $\langle 1|\widetilde{H}_{\mathrm{int}}^{-2}|2M\rangle$ vanishes. Moving $-E\,V\widetilde{H}_{\mathrm{int}}^{-2}V^\dagger = -E\,\mathrm{diag}(Z_L - 1, Z_R - 1)$ to the right-hand side casts Eq.~\eqref{eq:feshbach_schur} into the generalized eigenvalue problem
\begin{equation}
  \begin{pmatrix} 0 & \varepsilon_0 \\ \varepsilon_0 & 0 \end{pmatrix} |\psi_P\rangle \simeq E \begin{pmatrix} Z_L & 0 \\ 0 & Z_R \end{pmatrix} |\psi_P\rangle,
  \label{eq:app_gen_eig}
\end{equation}
with eigenvalues $E = \pm |\varepsilon_0|/\sqrt{Z_L Z_R} = \pm \widehat{E}_2$. Equivalently, $\langle 2j+1|\widetilde{H}_q|u_L\rangle = 0$ for all $0 \le j \le M-1$ leaves only the last bond in $\widetilde{H}_q|u_L\rangle = g_{2M}\alpha_M|L\rangle = \varepsilon_0|L\rangle$. Projecting $\widetilde{H}_q$ onto the orthonormal states $|\mathcal{L}\rangle = Z_L^{-1/2}|u_L\rangle$ and $|\mathcal{R}\rangle = Z_R^{-1/2}|u_R\rangle$ gives $\langle\mathcal{R}|\widetilde{H}_q|\mathcal{L}\rangle = \varepsilon_0/\sqrt{Z_L Z_R}$ and recovers Eq.~\eqref{eq:Heff_doublet} without matrix inversion. The exact leakage norm out of $\Pi_2 = |\mathcal{L}\rangle\langle\mathcal{L}| + |\mathcal{R}\rangle\langle\mathcal{R}|$ obeys $\|(\mathbb{I} - \Pi_2)\widetilde{H}_q|\mathcal{L}\rangle\| / \widehat{E}_2 = \sqrt{Z_R - 1}$ (and $\sqrt{Z_L - 1}$ from $|\mathcal{R}\rangle$), quantifying how larger $q$ suppresses excited-state coupling.

\emph{Odd-site chains.}---For $D = 2M + 1$ and $L = 2M$, the $(2M-1)$-site interior $\widetilde{H}_{\mathrm{int}}$ hosts a unique normalized zero mode $|z\rangle = \sum_{j=0}^{M-1} z_{2j+1}|2j+1\rangle$ on sublattice $B$, determined by $z_{2j+1}/z_1 = (-1)^j\prod_{i=0}^{j-1}(g_{2i+1}/g_{2i+2})$ and $\sum_{j=0}^{M-1} z_{2j+1}^2 = 1$. Keeping $P_3 = \mathrm{span}\{|0\rangle, |z\rangle, |L\rangle\}$ as the resonant subspace gives the bare couplings $v_L = \langle 0|\widetilde{H}_q|z\rangle = g_0 z_1$ and $v_R = \langle L|\widetilde{H}_q|z\rangle = g_{2M-1}z_{2M-1}$. Eliminating the nonzero-energy interior modes dresses $|0\rangle$ and $|L\rangle$ on sublattice $A$ with tails $|\tilde{u}_L\rangle = -g_0\widetilde{H}_{\mathrm{int}}^+|1\rangle$ and $|\tilde{u}_R\rangle = -g_{2M-1}\widetilde{H}_{\mathrm{int}}^+|2M-1\rangle$, where the Moore-Penrose pseudoinverse $\widetilde{H}_{\mathrm{int}}^+$ obeys $\widetilde{H}_{\mathrm{int}}\widetilde{H}_{\mathrm{int}}^+ = \mathbb{I}_Q - |z\rangle\langle z|$. Acting with $\widetilde{H}_{\mathrm{int}}$ shows that $|\tilde{u}_L\rangle$ solves the projected linear equation $\widetilde{H}_{\mathrm{int}}|\tilde{u}_L\rangle + g_0|1\rangle = v_L|z\rangle$, with the analogous relation for $|\tilde{u}_R\rangle$.

This equation admits a closed solution in terms of the full-chain zero-mode ratio $p_n = (-1)^n\prod_{j=0}^{n-1}(g_{2j}/g_{2j+1})$ and the cumulative weight $F_n = \sum_{j=0}^{n-1} z_{2j+1}^2$, which runs from $F_0 = 0$ to $F_M = 1$. Because $g_{2j}p_j + g_{2j+1}p_{j+1} = 0$ and $g_{2j}p_j z_{2j+1} = g_0 z_1 = v_L$ hold for every $j$, the combination $g_{2j}p_j(1 - F_j) + g_{2j+1}p_{j+1}(1 - F_{j+1})$ telescopes to $g_{2j}p_j z_{2j+1}^2 = v_L z_{2j+1}$ at site $|2j+1\rangle$. The dressed states $|u_{L,R}\rangle = |0, L\rangle + |\tilde{u}_{L,R}\rangle$ therefore read
\begin{equation}
  \begin{aligned}
    |u_L\rangle &= \sum_{n=0}^M p_n (1 - F_n) |2n\rangle, \\
    |u_R\rangle &= -\frac{v_R}{v_L} \sum_{n=0}^M p_n F_n |2n\rangle,
  \end{aligned}
  \label{eq:app_odd_raw}
\end{equation}
where $-(v_R/v_L)p_M = 1$ fixes $\langle L|u_R\rangle = 1$, satisfying $\widetilde{H}_q|u_L\rangle = v_L|z\rangle$, $\widetilde{H}_q|u_R\rangle = v_R|z\rangle$, and $|u_L\rangle - (v_L/v_R)|u_R\rangle = \sum_{n=0}^M p_n|2n\rangle \propto |\psi_0\rangle$ without subtracting large $O(N^{q/2})$ bulk hoppings. Since $|u_L\rangle$ and $|u_R\rangle$ both lie on sublattice $A$, we form their $2 \times 2$ overlap matrix $S_{\mu\nu} = \langle u_\mu|u_\nu\rangle$ for $\mu, \nu \in \{L, R\}$, whose matrix elements remain finite as $N \to \infty$ for $q \ge 3$. L\"owdin symmetric orthonormalization $(|\mathcal{L}\rangle, |\mathcal{R}\rangle) = (|u_L\rangle, |u_R\rangle) S^{-1/2}$ then produces the orthonormal basis $\{|\mathcal{L}\rangle, |z\rangle, |\mathcal{R}\rangle\}$ and yields Eq.~\eqref{eq:Heff_triplet} with $\tilde{\bm{v}} = S^{-1/2}(v_L, v_R)^T$ and $\widehat{E}_3 = \sqrt{\bm{v}^T S^{-1}\bm{v}}$.

\emph{Bounds on the band-center energies.}---We can bound the exact splitting directly from the two dressed states. For $D=2M+2$, let $T$ denote the block of $\widetilde H_q$ mapping the odd sublattice to the even one, with both indexed from north to south. Its diagonal entries are $g_{2i}$ and its subdiagonal entries are $g_{2i-1}$, so $E_1=1/\|T^{-1}\|_2$, where $\|\cdot\|_2$ is the operator norm. Write $p_j=|\langle 2j|\mathcal L\rangle|^2$ and $b_i=|\langle 2i+1|\mathcal R\rangle|^2$. Back substitution gives
\begin{equation}
 (T^{-1})_{ij}=
 \begin{cases}
 (-1)^{i-j}\sqrt{b_i p_j}/\widehat E_2, & j\le i,\\
 0, & j>i .
 \end{cases}
 \label{eq:app_inverse_hoppings}
\end{equation}
The quantity $S_N=\sum_{i=0}^M b_i\sum_{j=0}^i p_j$ is the probability that a site drawn from $|\mathcal L\rangle$ lies north of an independently drawn site from $|\mathcal R\rangle$. Alternating the signs of rows and columns removes the factor $(-1)^{i-j}$. The resulting matrix has Frobenius norm $\sqrt{S_N}/\widehat E_2$, and its matrix element between the unit vectors with components $\sqrt{p_j}$ and $\sqrt{b_i}$ is $S_N/\widehat E_2$. These give upper and lower bounds on the operator norm, respectively, hence
\begin{equation}
 \widehat E_2/\sqrt{S_N}\le E_1\le \widehat E_2/S_N .
 \label{eq:app_band_center_bounds}
\end{equation}
The corner entry also gives $E_1\le 1/|(T^{-1})_{M0}|=|\varepsilon_0|$. At fixed even-site residue and $q\ge3$, both $\widehat E_2$ and $|\varepsilon_0|=\widehat E_2\sqrt{Z_LZ_R}$ have finite positive limits (Appendix~\ref{app:thermodynamic}), which bounds $2E_1$ above and away from zero as $N\to\infty$.

The same inverse gives the decay rate on the negatively dimerized chain. Staggering the bonds multiplies each nonzero entry in Eq.~\eqref{eq:app_inverse_hoppings} by $e^{-\delta[2(i-j)+1]}$. For $\delta<0$ this factor is largest at the corner $(M,0)$, where it equals $e^{-\delta L}$. After the sign change above, the matrix is nonnegative and its operator norm increases monotonically with its entries. The corner entry and the maximal factor therefore give $E_1(0)e^{\delta L}\le E_1(\delta)\le|\varepsilon_0(0)|e^{\delta L}$.

On an odd-site chain the normalized bright state $|B\rangle$ belongs to the even sublattice and is orthogonal to the exact zero mode. Because $\widetilde H_q|u_{L,R}\rangle=v_{L,R}|z\rangle$, the bright state satisfies $\widetilde H_q|B\rangle=\widehat E_3|z\rangle$. The variational principle for $\widetilde H_q^2$ on the subspace orthogonal to the zero mode then gives $E_1^2\le\langle B|\widetilde H_q^2|B\rangle=\widehat E_3^2$.

\emph{Perturbative equivalence and observable projection.}---Scaling the end bonds as $V \to \lambda V$ connects both constructions to standard Schrieffer-Wolff perturbation theory on the resonant subspace $P_{\mathrm{res}} = P$ (even $D$) or $P_3$ (odd $D$). We define $H_1 = P_{\mathrm{res}}(V + V^\dagger)P_{\mathrm{res}}$ and $H_2 = -V\widetilde{H}_{\mathrm{int}}^+ V^\dagger$, together with $\mathcal{Z} = V(\widetilde{H}_{\mathrm{int}}^+)^2 V^\dagger$. Here $H_1 = 0$ for even $D$ because $P$ contains no interior site, whereas $H_2 = 0$ for odd $D$ because $\widetilde{H}_{\mathrm{int}}^+$ connects opposite sublattices while $|1\rangle, |L-1\rangle \in B$. Unitary Schrieffer-Wolff decoupling then gives $H_{\mathrm{SW}}^{(2)} = \lambda^2 H_2 - \frac{\lambda^4}{2}\{\mathcal{Z}, H_2\} + O(\lambda^6)$ for even $D$ and $H_{\mathrm{SW}}^{(3)} = \lambda H_1 - \frac{\lambda^3}{2}\{\mathcal{Z}, H_1\} + O(\lambda^5)$ for odd $D$, matching time-averaged interaction-picture perturbation theory over the nonzero modes of $\widetilde{H}_{\mathrm{int}}$. Both Eqs.~\eqref{eq:Heff_doublet} and \eqref{eq:Heff_triplet} share the resummed form $(\mathbb{I} + \lambda^2\mathcal{Z})^{-1/2}(\lambda H_1 + \lambda^2 H_2)(\mathbb{I} + \lambda^2\mathcal{Z})^{-1/2}$, whose expansion $(\mathbb{I} + \lambda^2\mathcal{Z})^{-1/2} = \mathbb{I} - \frac{\lambda^2}{2}\mathcal{Z} + \cdots$ matches Schrieffer-Wolff theory through fourth and third order while resumming polar norm renormalization to all orders. Finally, when evaluating $Q_z(\tau_q)$ inside a truncated subspace with projector $\Pi$, $(\Pi s_z \Pi)^2$ differs from $\Pi s_z^2 \Pi$. We therefore project $(s_z)_{\mathrm{eff}} = \Pi s_z \Pi$ and $(s_z^2)_{\mathrm{eff}} = \Pi s_z^2 \Pi$ separately and compute $Q_z^{\mathrm{eff}} = \langle(s_z^2)_{\mathrm{eff}}\rangle - \langle(s_z)_{\mathrm{eff}}\rangle^2$.

\section{Polar Dwell Times and Variance Bounds}
\label{app:thermodynamic}

\begin{table*}[t]
  \caption{Thermodynamic-limit ($N \to \infty$) classification across all $2q$ residue classes $r = N \bmod 2q$ for $q = 3, 4$, and $6$, grouped by southern spin remainder $s = N \bmod q$ into odd-site triplets ($r = s$, $d_{\mathrm{eff}} = 3$) and even-site doublets ($r = q + s$, $d_{\mathrm{eff}} = 2$). Listed are the rescaled splittings $\widehat{E}_{3,\infty}$ and $\widehat{E}_{2,\infty}$, north-pole zero-mode weight $w_{0,\infty}$, and the first slow-envelope peak normalized Fisher information $Q_{z,\max}^{(2,3)}$ and rescaled time $\tau_*^{(2,3)}$ of the asymptotic boundary models.}
  \label{tab:asymptotic}
  \begin{ruledtabular}
  \begin{tabular}{cc|ccccc|cccc}
    & & \multicolumn{5}{c|}{Odd-site triplet ($r = s$, $d_{\mathrm{eff}} = 3$)} & \multicolumn{4}{c}{Even-site doublet ($r = q + s$, $d_{\mathrm{eff}} = 2$)} \\
    $q$ & $s$ & $r$ & $\widehat{E}_{3,\infty}$ & $w_{0,\infty}$ & $Q_{z,\max}^{(3)}$ & $\tau_*^{(3)}$ & $r$ & $\widehat{E}_{2,\infty}$ & $Q_{z,\max}^{(2)}$ & $\tau_*^{(2)}$ \\
    \hline
    3 & 0 & 0 & 1.764 & 0.438 & 1.000 & 0.890 & 3 & 0.621 & 1.000 & 1.265 \\
    3 & 1 & 1 & 2.463 & 0.616 & 1.000 & 0.780 & 4 & 0.875 & 1.000 & 1.094 \\
    3 & 2 & 2 & 3.039 & 0.691 & 1.000 & 0.730 & 5 & 1.020 & 1.000 & 1.136 \\
    \hline
    4 & 0 & 0 & 4.282 & 0.488 & 1.000 & 0.367 & 4 & 0.983 & 1.000 & 0.799 \\
    4 & 1 & 1 & 6.766 & 0.749 & 1.000 & 0.318 & 5 & 1.690 & 1.000 & 0.511 \\
    4 & 2 & 2 & 9.546 & 0.851 & 0.992 & 0.329 & 6 & 2.247 & 1.000 & 0.437 \\
    4 & 3 & 3 & 12.26 & 0.896 & 0.858 & 0.256 & 7 & 2.658 & 1.000 & 0.433 \\
    \hline
    6 & 0 & 0 & 25.93 & 0.499 & 1.000 & 0.061 & 6 & 2.208 & 1.000 & 0.356 \\
    6 & 1 & 1 & 47.67 & 0.823 & 1.000 & 0.053 & 7 & 4.729 & 1.000 & 0.169 \\
    6 & 2 & 2 & 79.72 & 0.928 & 0.776 & 0.039 & 8 & 7.686 & 1.000 & 0.108 \\
    6 & 3 & 3 & 119.8 & 0.965 & 0.458 & 0.026 & 9 & 10.78 & 1.000 & 0.083 \\
    6 & 4 & 4 & 165.7 & 0.980 & 0.274 & 0.019 & 10 & 13.70 & 1.000 & 0.072 \\
    6 & 5 & 5 & 215.2 & 0.987 & 0.173 & 0.015 & 11 & 16.24 & 1.000 & 0.070 \\
  \end{tabular}
  \end{ruledtabular}
\end{table*}

To evaluate the $N \to \infty$ limit at fixed residue $r$, we separate each lattice sum into northern, $\ell \ll L$, and southern, $L - \ell \ll L$, boundary regions, since bulk terms at $\ell \sim O(L)$ scale as $L^{-q/2}$ and vanish in norm for $q \ge 3$. Near a polar boundary starting from spin offset $a$, the squared hopping ratio approaches $\prod_{i=1}^q \frac{2qj + a + i}{2qj + a + q + i} = k_a(j+1)/k_a(j)$, where $k_a(n)$ and the polar dwell time $\mathcal{T}_a = \sum_{n=0}^\infty k_a(n)$ are defined in Eq.~\eqref{eq:boundary_series}. At the north pole $a = 0$, this relation gives $|c_{2n}/c_0|^2 \to k_0(n)/k_0(0)$. Using $\Gamma(z + \frac{1}{2})/\Gamma(z) \sim z^{1/2}$, one obtains $k_a(n) = (2qn)^{-q/2}[1 - \frac{2a+1}{8n} + O(n^{-2})] \simeq 1/g_{2n}$, matching the local cell transit time $2/v(2n) = 1/g_{2n}$; for $q \ge 3$ the series converges and is summed via a Hurwitz-zeta tail.

Across the full chain of $N = 2qM + a$ spins ($0 \le a < 2q$), the hopping product obeys the exact identity $\prod_{j=0}^{n-1}(g_{2j}^2/g_{2j+1}^2) = [k_0(n)k_a(M-n)]/[k_0(0)k_a(M)]$ for $0 \le n \le M$. At fixed $m = M - n \ll M$, $k_0(M-m)/k_a(M) \to 1$ matches the northern and southern $(2qn)^{-q/2}$ tails with unit prefactor, while telescoping $\Gamma(z+1) = z\Gamma(z)$ at $n = 0$ gives $k_a(0) k_{a+q}(0) = a!/(a+q)!$. Because $k_a(n)$ decreases strictly with $n$, the ratio $k_a(M - n)/k_a(M) \le k_a(\lceil M/2\rceil)/k_a(M) \to 2^{q/2}$ is uniformly bounded across $n \le M/2$ (and symmetrically on the southern half), justifying termwise limits by dominated convergence. On an odd-site chain with $L = 2M$ and $N = 2qM + s$, the exact zero mode normalized to $c_0 = 1$ approaches $|c_{L - 2m}|^2 \to k_s(m)/k_0(0)$ at $m \ll M$ steps from $|L\rangle$. Summing over both ends gives $\sum_{n=0}^M |c_{2n}|^2 \to (\mathcal{T}_0 + \mathcal{T}_s)/k_0(0)$, which establishes Eq.~\eqref{eq:w0_limit}. On an even-site chain with $L = 2M + 1$ and $N = 2qM + q + s$, the squared amplitudes of $|u_L\rangle$ approach $|\langle 2n|u_L\rangle|^2 \to k_0(n)/k_0(0)$ near $s_z = +1$ and $|\langle 2M-2m|u_L\rangle|^2 \to k_{q+s}(m)/k_0(0)$ near $s_z = -1$, since site $2M - 2m$ sits $2m + 1$ steps from $|L\rangle$ and shifts the southern spin offset to $q + s$. Hence $Z_L \to (\mathcal{T}_0 + \mathcal{T}_{q+s})/k_0(0)$ and $m_L \to (\mathcal{T}_0 - \mathcal{T}_{q+s})/(\mathcal{T}_0 + \mathcal{T}_{q+s})$. Matching from $|L\rangle$ likewise gives $Z_R \to (\mathcal{T}_s + \mathcal{T}_q)/k_s(0)$ and $m_R \to -(\mathcal{T}_s - \mathcal{T}_q)/(\mathcal{T}_s + \mathcal{T}_q)$. Using $|\varepsilon_0| \to [k_0(0)k_s(0)]^{-1/2}$ in Eq.~\eqref{eq:Heff_doublet} cancels $k_0(0)k_s(0)$ against $Z_L Z_R$ and yields
\begin{equation}
  \widehat{E}_{2,\infty}(q, s) = \frac{1}{\sqrt{(\mathcal{T}_0 + \mathcal{T}_{q+s})(\mathcal{T}_s + \mathcal{T}_q)}}.
  \label{eq:app_E2_inf}
\end{equation}
Log-convexity of the Gamma function ensures that $\Gamma(n + x)/\Gamma(n + x + \frac{1}{2})$ decreases strictly with $x > 0$, so $k_a(n)$ and $\mathcal{T}_a$ decrease strictly with $a \ge 0$. Since $q + s > 0$ and $s < q$, we have $\mathcal{T}_0 > \mathcal{T}_{q+s}$ and $\mathcal{T}_s > \mathcal{T}_q$ for all $0 \le s < q$, proving $m_L > 0 > m_R$ in every doublet class. For odd-site triplets ($N = 2qM + s$), rescaling $(|u_L\rangle, |u_R\rangle)$ in Eq.~\eqref{eq:app_odd_raw} by $\sqrt{k_0(0)}\,\mathrm{diag}(1, -v_L/v_R)$ yields the asymptotic coupling vector $\bar{\bm{v}} = \mathcal{T}_B^{-1/2}(1, -1)^T$ with $\mathcal{T}_B = \mathcal{T}_q + \mathcal{T}_{q+s}$, and decomposes the overlap matrix into northern and southern polar sums $\bar{S} = \bar{S}^{(+)} + \bar{S}^{(-)}$,
\begin{equation}
  \begin{aligned}
    \bar{S}^{(+)} &= \sum_{n=0}^\infty k_0(n)\bm{\eta}_N(n)\bm{\eta}_N(n)^T, \\
    \bar{S}^{(-)} &= \sum_{m=0}^\infty k_s(m)\bm{\eta}_S(m)\bm{\eta}_S(m)^T,
  \end{aligned}
  \label{eq:app_Sbar}
\end{equation}
where $\bm{\eta}_N(n) = [1 - f_N(n),\, f_N(n)]^T$ and $\bm{\eta}_S(m) = [f_S(m),\, 1 - f_S(m)]^T$ in terms of the partial dwell fractions $f_N(n) = \sum_{j=0}^{n-1} k_q(j)/\mathcal{T}_B$ and $f_S(m) = \sum_{j=0}^{m-1} k_{q+s}(j)/\mathcal{T}_B$. Then $\widehat{E}_{3,\infty}(q, s) = \sqrt{\bar{\bm{v}}^T \bar{S}^{-1}\bar{\bm{v}}}$ with $\tilde{\bm{v}} = \bar{S}^{-1/2}\bar{\bm{v}}$. Within $\{|\mathcal{L}\rangle, |z\rangle, |\mathcal{R}\rangle\}$, $(s_z^2)_{\mathrm{eff}} \to \mathbb{I}_3$, while $(s_z)_{\mathrm{eff}}$ blocks into $\bar{S}^{-1/2}(\bar{S}^{(+)} - \bar{S}^{(-)})\bar{S}^{-1/2}$ on $\{|\mathcal{L}\rangle, |\mathcal{R}\rangle\}$ and $\langle z|s_z|z\rangle \to (\mathcal{T}_q - \mathcal{T}_{q+s})/\mathcal{T}_B$. Evolving Eq.~\eqref{eq:Heff_triplet} from the normalized projection $\Pi_3|0\rangle/\|\Pi_3|0\rangle\|$ with $(\langle\mathcal{L}|0\rangle, \langle\mathcal{R}|0\rangle)^T \propto \bar{S}^{-1/2}(1, 0)^T$ yields $Q_{z,\max}^{(3)}$ and $\tau_*^{(3)}$. Table~\ref{tab:asymptotic} lists the resulting $N \to \infty$ boundary-model parameters across all $2q$ residue classes for $q = 3, 4$, and $6$, reproducing the asymptotic curves in Fig.~\ref{fig:limit}. Nonresonant bulk modes superpose quasiperiodic higher-frequency modulations around these slow envelopes that are most visible at $q = 3$.

To prove the all-time variance ceiling in Eq.~\eqref{eq:qz_ceiling} for odd $D$, expand $|0\rangle = c_0|\psi_0\rangle + \sum_{m \ge 1} c_m(|\psi_{+m}\rangle + |\psi_{-m}\rangle)/\sqrt{2}$, where $w_0 = |c_0|^2$ and $\sum_{m \ge 1} |c_m|^2 = 1 - w_0$. At any time $\tau_q$, the return amplitude satisfies $|\langle 0 | \psi(\tau_q) \rangle| = |w_0 + \sum_{m \ge 1} |c_m|^2 \cos(E_m\tau_q)| \ge \max(0, 2w_0 - 1)$, so $P_0(\tau_q) = |\langle 0 | \psi(\tau_q) \rangle|^2 \ge p_{\min} \equiv [\max(0, 2w_0 - 1)]^2$. Every accessible site obeys $s_z(\ell) \in [s_{\min}, 1]$ with $s_{\min} = -1 + 2s/N = 1 - 2qL/N$. Setting $Y = 1 - s_z \in [0, d]$ with $d = 1 - s_{\min} = 2qL/N$, $Y(d - Y) \ge 0$ gives the Bhatia-Davis bound $\mathrm{Var}(s_z) = \mathrm{Var}(Y) \le \langle Y\rangle(d - \langle Y\rangle)$~\cite{Bhatia2000}. Assigning at least probability $p_{\min} > 1/2$ to $Y = 0$ restricts $\langle Y\rangle \le d(1 - p_{\min}) < d/2$, where $\mu(d - \mu)$ increases monotonically, yielding $\mathrm{Var}(s_z) \le (2qL/N)^2 p_{\min}(1 - p_{\min})$. Requiring $p_{\min} > 1/2$ gives $2w_0 - 1 > 1/\sqrt{2}$, or $w_0 > (1 + 1/\sqrt{2})/2 \approx 0.8536$. Finally, in the mirror odd-site class $r = 0$ ($s = 0$, $L = 2M$), both $|0\rangle$ and $|L\rangle$ lie on sublattice $A$ while $[\mathcal{P}, \widetilde{H}_q] = 0$ decouples $|\pm\rangle = (|0\rangle \pm |L\rangle)/\sqrt{2}$. For $|\psi(\tau_q)\rangle = e^{-i\widetilde{H}_q\tau_q}|0\rangle$, reality of $\widetilde{H}_q$ and $\Gamma e^{-i\widetilde{H}_q\tau_q}\Gamma = e^{+i\widetilde{H}_q\tau_q}$ keep $\alpha = \langle 0|\psi(\tau_q)\rangle$ and $\beta = \langle L|\psi(\tau_q)\rangle$ real, whereas unitarity within each mirror sector bounds $|\alpha \pm \beta| = |\langle\pm|e^{-i\widetilde{H}_q\tau_q}|\pm\rangle| \le 1$; hence $|\alpha| + |\beta| = \max(|\alpha + \beta|, |\alpha - \beta|) \le 1$ and the bare-pole GHZ fidelity satisfies $F_{\mathrm{GHZ}}(\tau_q) = \frac{1}{2}(|\alpha| + |\beta|)^2 \le 1/2$ at all times.

The nondegenerate spectrum of the full Dicke chain gives the infinite-time average $\overline P_0=\sum_j|\langle E_j|0\rangle|^4$. Chiral pairing bounds $\overline P_0\le 1/2$ on even-site chains, while the zero mode alone gives $\overline P_0\ge w_0^2$ on odd-site chains ($q=4$: $w_0^2\to0.803$ for $N=8k+3$ as $k\to\infty$, compared with $\overline P_0\le1/2$ for $N=8k+4$).

\section{Continuum Dirac Limit and Real-Space Chiral Marker}
\label{app:topology}

To derive the continuum Dirac Hamiltonian~\eqref{eq:H_dirac}, we substitute $c_{2n} = (-1)^n \psi_A(2n)$ and $c_{2n+1} = (-1)^n \psi_B(2n+1)$ into the discrete eigenvalue equations $g_{2n-1}c_{2n-1} + g_{2n}c_{2n+1} = E c_{2n}$ and $g_{2n}c_{2n} + g_{2n+1}c_{2n+2} = E c_{2n+1}$:
\begin{equation}
  \begin{aligned}
    g_{2n}\psi_B(2n+1) - g_{2n-1}\psi_B(2n-1) &= E\,\psi_A(2n), \\
    g_{2n}\psi_A(2n) - g_{2n+1}\psi_A(2n+2) &= E\,\psi_B(2n+1).
  \end{aligned}
  \label{eq:app_staggered}
\end{equation}
Expanding $g$ and $\psi_{A,B}$ to first order around $\ell = 2n$ in the first line and $\ell = 2n + 1$ in the second gives
\begin{equation}
  \begin{aligned}
    \left[ 2g(\ell)\partial_\ell + g'(\ell) \right] \psi_B(\ell) &= E\,\psi_A(\ell), \\
    -\left[ 2g(\ell)\partial_\ell + g'(\ell) \right] \psi_A(\ell) &= E\,\psi_B(\ell),
  \end{aligned}
  \label{eq:app_dirac_components}
\end{equation}
which is Eq.~\eqref{eq:H_dirac}. Rescaling $\psi_{A,B} = \tilde{\psi}_{A,B}/\sqrt{g}$ cancels $g'$ via $[2g\partial_\ell + g'](g^{-1/2}\tilde{\psi}) = 2g^{1/2}\partial_\ell\tilde{\psi}$ and maps Eq.~\eqref{eq:app_dirac_components} to $i\sigma_y\partial_u\tilde{\psi} = E\tilde{\psi}$ in $du = d\ell/[2g(\ell)]$ with norm $\int (|\tilde{\psi}_A|^2 + |\tilde{\psi}_B|^2)\,du$. Under $g_{2n}(\delta) = e^\delta g_{2n} \simeq (1+\delta)g_{2n}$ and $g_{2n+1}(\delta) = e^{-\delta} g_{2n+1} \simeq (1-\delta)g_{2n+1}$, the expansion adds $+2\delta\, g(\ell)\psi_{B,A}(\ell)$ and generates the Dirac mass $2\delta\, g(\ell)\sigma_x$.

For an open chain of $2M_c$ sites ($M_c$ unit cells) without translational invariance, we diagnose the bulk phase across $\delta$ using the real-space chiral winding marker~\cite{MondragonShem2014}. Diagonalizing $\widetilde{H}_q(\delta) = \sum_a E_a |\phi_a\rangle\langle\phi_a|$ defines the spectrally flattened operator $Q = \sum_a \mathrm{sgn}(E_a) |\phi_a\rangle\langle\phi_a|$, which satisfies $\{Q, \Gamma\} = 0$ and splits into off-diagonal sublattice blocks $Q_{AB} = P_A Q P_B$ and $Q_{BA} = P_B Q P_A$. With unit-cell position operator $X = \sum_{n=0}^{M_c-1} n(|2n\rangle\langle 2n| + |2n+1\rangle\langle 2n+1|)$, the symmetrized local marker in cell $n$ is
\begin{equation}
  \begin{split}
    \nu(n) = \frac{1}{2} \sum_{\sigma = 0, 1} \langle 2n+\sigma | \bigl( &Q_{BA}[X, Q_{AB}] \\
    &- Q_{AB}[X, Q_{BA}] \bigr) | 2n+\sigma \rangle,
  \end{split}
  \label{eq:app_marker}
\end{equation}
whose interior average $\bar{\nu}_{\mathrm{bulk}}$ over the central half of the chain, $0.25 \le n / M_c < 0.75$, converges to $1$ for $\delta < 0$, $0$ for $\delta > 0$, and $1/2$ at the critical point $\delta = 0$.

\section{Exact Segment Propagator and Stroboscopic Solver}
\label{app:synthesis}

In segment $k$ of Sec.~\ref{subsec:synthesis_c4}, the toggling-frame Hamiltonian $H_k = (-1)^k \Omega I_x - g_a J_{\phi_k} I_z$ commutes with $J_{\phi_k}$. On each eigenspace of $J_{\phi_k}$ with eigenvalue $m \in \{-J, \ldots, J\}$, $H_k(m) = \omega(m)\, \bm{u}_k(m)\cdot\bm{I}$ describes precession of the spin-$I$ ancilla at rate $\omega(m) = \sqrt{\Omega^2 + g_a^2 m^2}$ around the unit axis $\bm{u}_k(m) = [(-1)^k\Omega, 0, -g_a m]/\omega(m)$. Because $\bm{u}_k(m)\cdot\bm{I}$ has eigenvalues $\{-I, -I+1, \ldots, I\}$, rotating by $2\pi n_d$ around $\bm{u}_k(m)$ produces the $m$-independent scalar $\exp[-i\,2\pi n_d \bm{u}_k(m)\cdot\bm{I}] = (-1)^{2 I n_d} \mathbb{I}$. For $t_{\mathrm{seg}} = 2\pi n_d / \Omega$, subtracting $\Omega t_{\mathrm{seg}} = 2\pi n_d$ from $\omega(m)t_{\mathrm{seg}}$ gives
\begin{equation}
  \begin{split}
    e^{-i t_{\mathrm{seg}} H_k(m)} &= (-1)^{2 I n_d} \\
    &\quad \times \exp\!\left\{ -i t_{\mathrm{seg}} \left[ \omega(m) - \Omega \right] \bm{u}_k(m)\cdot\bm{I} \right\}.
  \end{split}
  \label{eq:app_exact_seg}
\end{equation}
Substituting $\omega(m)\bm{u}_k(m)\cdot\bm{I} = H_k(m)$ gives $\overline{H}_k = [1 - \Omega/\omega(J_{\phi_k})]H_k$, whose Taylor expansion in $g_a J_{\phi_k}/\Omega$ yields Eq.~\eqref{eq:Hk_series}. By contrast, diagonalizing $H_{\mathrm{sa}}$ via $U_{\mathrm{FN}} = \exp[i\arctan(g_a J_z / \Omega) I_y]$ gives $U_{\mathrm{FN}}^\dagger H_{\mathrm{sa}} U_{\mathrm{FN}} = \omega(J_z) I_x = [\Omega + \frac{g_a^2}{2\Omega}J_z^2 - \frac{g_a^4}{8\Omega^3}J_z^4 + \cdots]I_x$, explaining the factor-of-three enhancement of $-\frac{3g_a^4}{8\Omega^3}J_{\phi_k}^4 I_x$ under sudden switching once $U_{\mathrm{FN}}$ is included. In a four-segment cycle $U_4$, the leading Baker-Campbell-Hausdorff cross-commutator average of the quadratic terms evaluates to $-\frac{i t_{\mathrm{seg}}}{8}\sum_{k>\ell}[\overline{H}_k^{(2)}, \overline{H}_\ell^{(2)}] = \frac{g_a^4 t_{\mathrm{seg}}}{32\Omega^2} J_z[2J(J+1) - 2J_z^2 - 1]I_x^2$, which breaks chiral symmetry at order $g_a^4/\Omega^3$ and cancels identically in the 8-segment palindrome $U_8$.

In our exact numerical benchmarks, we avoid catastrophic cancellation in $\omega(m) - \Omega$ at $\Omega / g_a \gg 1$ by evaluating the phase in Eq.~\eqref{eq:app_exact_seg} in rationalized form, $\theta(m) = t_{\mathrm{seg}} g_a^2 m^2 / [\omega(m) + \Omega]$, and constructing the exact deviation matrix $\Delta_k = (-1)^{-2In_d} e^{-i t_{\mathrm{seg}} H_k} - \mathbb{I}$ directly in the $(N+1)(2I+1)$-dimensional product space. Composing segments via $\Delta_{BA} = \Delta_B + \Delta_A + \Delta_B \Delta_A$ builds the exact single-cycle deviation $\Delta_{\mathrm{cyc}}$ for $U_4$, $U_8$, and $U_{16}$ in machine precision. Converting $U_{\mathrm{cyc}} = \mathbb{I} + \Delta_{\mathrm{cyc}}$ to a Hermitian generator via the Cayley transform $K = i(2\mathbb{I} + \Delta_{\mathrm{cyc}})^{-1}\Delta_{\mathrm{cyc}}$ and diagonalizing $K$ once, with cycle eigenvalues $[(1 - i\kappa)/(1 + i\kappa)]^{M_{\mathrm{cyc}}}$, yields the exact stroboscopic state at any integer cycle count $M_{\mathrm{cyc}}$ in $O(D_{\mathrm{tot}}^2)$ operations per sample while keeping unitary and state-norm errors below $3 \times 10^{-14}$ across $1.4 \times 10^9$ supercycles. At each sample time, a thin singular value decomposition of the $(N+1) \times (2I+1)$ state matrix evaluates the exact symmetric logarithmic derivative quantum Fisher information matrix of $\rho_J = \mathrm{Tr}_I(|\Psi\rangle\langle\Psi|)$ without forming dense $(N+1) \times (N+1)$ matrices.

\bibliography{refs}

\end{document}